\documentclass[11pt]{article}

\usepackage[a4paper,margin=1in]{geometry}

\usepackage{amsmath}
\usepackage{amssymb}
\usepackage{graphicx}
\usepackage{authblk}
\usepackage{setspace}

\usepackage{tikz}
\usepackage[most]{tcolorbox}
\usepackage{float}
\usepackage{subcaption}
\usepackage{url}
\usepackage{booktabs}
\usepackage{multirow}

\usepackage[
  bookmarksnumbered,
  colorlinks=true,
  linkcolor=blue,
  citecolor=blue,
  urlcolor=blue
]{hyperref}

\date{}

\begin{document}

\title{Subpopulation Treatment Effect Pattern Plot (STEPP): A Computationally Efficient Bayesian Approach for Binary Outcomes}

\author{Luca Benetti$^1$, Marco Bonetti$^2$, Bernard F. Cole$^3$, Richard D. Gelber$^4$\\
\textit{$^1$Human Technopole, Milan, Italy; $^2$Bocconi University, Milan, Italy; $^3$University of Vermont, Burlington, Vermont, U.S.A.;
$^4$Harvard University, Boston, Massachusetts, U.S.A.}
\\}

\maketitle

\begin{abstract}
{The Subpopulation Treatment Effect Pattern Plot (STEPP) is an established framework for exploring treatment-effect heterogeneity across a continuous covariate, in which the study population is divided into a sequence of overlapping subpopulations, allowing larger subpopulation sizes, and treatment effects are compared across them to characterize how treatment efficacy varies over the covariate range. We propose Bayesian STEPP (B-STEPP), a new Bayesian exploratory methodology for treatment-effect heterogeneity that exploits the overlapping STEPP design to construct a joint probabilistic model of the treatment-effect pattern, naturally accounting for the dependence induced by individuals shared across subpopulations. The resulting joint posterior provides direct probabilistic inference on subpopulation-specific treatment effects and on the magnitude of treatment-effect heterogeneity across the entire pattern. For binary outcomes, we introduce a design-calibrated Beta prior that adapts the prior contribution to the degree of overlap. Together with Beta--Binomial conjugacy, this modeling choice yields a computationally efficient implementation requiring neither iterative model fitting nor MCMC. Simulation studies investigated the finite-sample behavior of B-STEPP across different treatment-effect patterns and demonstrated substantial computational gains over permutation-based STEPP, extending the practical applicability of the methodology to large studies. An application to the Aspirin/Folate Polyp Prevention Study illustrates how B-STEPP provides a unified posterior characterization of treatment-effect heterogeneity in practice.}
\end{abstract}
\vspace{0.5em}

\section{Introduction}
\label{intro_bstepp_chapter}

Randomized controlled trials (RCTs) are the gold standard for evaluation of treatment effectiveness in health technology assessment (HTA), as they control bias through randomization. In most cases, when comparing the efficacy of two treatments, a primary analysis will be based on the entire study population. However, treatment effects may be heterogeneous across subpopulations defined by prognostic profiles. In these cases, a ``one-size-fits-all'' treatment recommendation based on a primary analysis of an RCT may overlook important information necessary to ensure appropriate clinical decisions mainly for individual patients \cite{willke2012concepts}.

\noindent A standard approach for investigating heterogeneity of treatment effect (HTE) is subgroup analysis \cite{rothwell2005subgroup,wang2007statistics}, which partitions the study population into disjoint subsets according to specific covariates or risk factors and estimates treatment within each subgroup \cite{lagakos2006challenge}.

\noindent Despite its widespread use, subgroup analysis presents several important limitations. First, subgroup analyses often suffer from reduced statistical power due to the smaller number of patients available within each subgroup \cite{lazar2016identifying}. Second, categorizing continuous variables often based on arbitrary cut-offs may result in substantial information loss, particularly when the relationship between baseline characteristics and treatment efficacy is continuous, which is typically the case \cite{royston2006dichotomizing}. Finally, investigating multiple subgroup effects separately increases the probability of chance (false-positive) findings, a problem commonly referred to as multiplicity \cite{wang2007statistics} or type-I error inflation. Moreover, subgroups are often defined using arbitrary cut-off points that may not correspond to clinically meaningful distinctions and may introduce additional bias \cite{lagakos2006challenge,wang2007statistics}.

\noindent Predictive HTE analysis has been proposed to address some of these limitations \cite{kent2020predictive}. It relies on regression models that include baseline covariates, treatment indicators, and treatment--covariate interaction terms as predictors. This framework allows the simultaneous consideration of multiple patient characteristics in estimating individualized treatment effects. Despite these advantages, predictive HTE analyses remain potentially vulnerable to multiplicity issues and rely heavily on correctness of the model specification.

\noindent In recent years, machine learning approaches have emerged as powerful tools for investigating treatment-effect heterogeneity, as they can flexibly "learn" complex functional forms and interaction structures directly from the data, reducing the need to prespecify the form of treatment-effect variation \cite{hahn2020bayesian,henderson2020individualized,glynn2024integrating,hu2021estimating}. These approaches are particularly attractive when heterogeneity may arise from multiple covariates and complex interaction structures, although estimation of highly tailored treatment effects in such settings can be data demanding, as sufficient information is needed across increasingly specific regions of the covariate space.

\noindent Alongside these developments, there remains a role for methods specifically designed to explore subgroup-specific treatment effects in an interpretable manner. An intuitive and clinically interpretable framework is the Subpopulation Treatment Effect Pattern Plot (STEPP) \cite{bonetti2000graphical}. STEPP focuses on continuous covariates and constructs a sequence of overlapping subpopulations along the covariate of interest, within which treatment effects are estimated using standard methods. This design avoids arbitrary cutpoints while maintaining adequate sample sizes through the overlap, and requires relatively few modeling assumptions. The resulting treatment-effect pattern provides a graphical representation of how treatment effects vary as covariate values range from low to high. In addition to graphical exploration, STEPP incorporates formal significance-testing procedures for assessing treatment-effect heterogeneity \cite{bonetti2004patterns,bonetti2009small}. These features make STEPP an attractive framework for exploring treatment-effect heterogeneity.

\noindent In this paper, we propose a first implementation of Bayesian STEPP (B-STEPP). For binary outcomes, B-STEPP is a Bayesian framework that leverages the overlapping-subpopulation design of STEPP to construct a joint probabilistic model for treatment-effect heterogeneity. The proposed framework provides a unified approach to treatment-effect estimation and uncertainty quantification, explicitly accounting for the dependence induced by overlapping subpopulations and enabling direct posterior probabilistic statements about treatment-effect estimation and the assessment of heterogeneity. More generally, the Bayesian formulation is particularly useful in this setting because it allows uncertainty about treatment-effect heterogeneity to be expressed directly through posterior probabilities, rather than relying solely on hypothesis testing.

Indeed, in addition to the estimation of subpopulation-specific treatment effects, B-STEPP provides a joint posterior characterization of the treatment-effect pattern along the covariate (or risk index) of interest. This allows for making direct probabilistic statements about both local and global treatment-effect heterogeneity and naturally propagates uncertainty arising from the overlapping construction. The proposed model admits conjugate posterior updating, avoiding iterative model fitting and resulting in a computationally efficient implementation. While developed here for binary outcomes, the underlying construction is not outcome-specific and provides a basis for extensions to other outcome types (e.g. continuous, time-to-event).

The performance of B-STEPP is investigated through a comprehensive simulation study assessing its ability to recover treatment-effect patterns and detect treatment-effect heterogeneity under different scenarios. We also evaluate the statistical benefits of exploiting the overlapping STEPP structure through comparison with an analysis based on disjoint subpopulations, and compare B-STEPP with the traditional frequentist STEPP procedure in terms of inferential and computational performance. Finally, we assess the behavior of the design-calibrated prior across different choices of the STEPP smoothing parameters. The practical use of the framework is illustrated through an application to the Aspirin/Folate Polyp Prevention Study, where B-STEPP is used to investigate treatment-effect heterogeneity across age-defined subpopulations.

The remainder of the paper is organized as follows. Section~\ref{bstepp} introduces the proposed B-STEPP methodology. Section~\ref{simulation} evaluates its performance through simulation studies, while Section~\ref{applications} presents the application to the Aspirin/Folate Polyp Prevention Study. Section~\ref{discussion} concludes with a discussion of the main findings, limitations, and future directions. Additional results and simulation studies are provided in the Supplementary Material.

\section{Bayesian STEPP for binary outcomes (Binary B-STEPP)}
\label{bstepp}

\subsection{STEPP construction and elementary partition}
\label{stepp_partition}

Consider a random sample of $n$ individuals from a two-treatment randomized controlled trial. For each individual $i=1,\ldots,n$, let $Y_i\in\{0,1\}$ denote the binary outcome, $Z_i\in\{0,1\}$ the treatment indicator, and $\boldsymbol{X}_i$ a vector of baseline covariates. We assume that one continuous covariate, or summary of $\boldsymbol{X}_i$ denoted by $\tilde X$, is of primary interest for the investigation of treatment-effect heterogeneity.

Following the sliding-window STEPP construction \cite{bonetti2000graphical,bonetti2004patterns}, individuals are ordered according to $\tilde X$ and grouped into $m$ potentially overlapping subpopulations $S_1,\ldots,S_m$. The construction is governed by two smoothing parameters: $r_2$, the number of subjects in each STEPP subpopulation, and $r_1$, the maximum number of subjects shared by two consecutive subpopulations. As the window moves along the ordered covariate distribution, $r_2-r_1$ subjects are replaced by new subjects with larger values of $\tilde X$. The choice of $(r_1,r_2)$ therefore determines both the degree of overlap and the number of STEPP subpopulations.

\begin{figure}[]
	\centering
	\begin{tikzpicture}[scale=0.8]
		\fill[color=gray!10] (2, 0) rectangle (4,2);
		\fill[color=gray!20] (4, 0) rectangle (5,3);
		\fill[color=gray!10] (5, 1) rectangle (7,3);
		\fill[color=gray!10] (8, 2) rectangle (9,4);
		\draw (0, 0) rectangle (5, 1);
		\draw (2, 1) rectangle (7, 2);
		\draw (4, 2) rectangle (9, 3);
		\draw (8, 3) rectangle (13, 4);
		\draw[dashed] (2, 0) -- (2, 1);
		\draw[dashed] (4, 0) -- (4, 2);
		\draw[dashed] (5, 1) -- (5, 3);
		\draw[dashed] (7, 2) -- (7, 3);
		\draw[dashed] (8, 2) -- (8, 3);
		\draw[dashed] (9, 3) -- (9, 4);
		\draw (0, 3.3) -- (0, 3.4) -- (5, 3.4) --(5, 3.3);
		\node at (2.5, 3.4) [anchor=south] {$S_1$};
		\draw (2, 4.3) -- (2, 4.4) -- (7, 4.4) --(7, 4.3);
		\node at (4.5, 4.4) [anchor=south] {$S_2$};
		\draw (4, 5.3) -- (4, 5.4) -- (9, 5.4) -- (9, 5.3);
		\node at (6.5, 5.4) [anchor=south] {$S_3$};
		\draw (8, 6.3) -- (8, 6.4) -- (13, 6.4) --(13, 6.3);
		\node at (10.5, 6.4) [anchor=south] {$S_4$};
		\draw (0, -0.4) -- (13, -0.4);
		\draw (0, -0.3) -- (0, -0.4);
		\draw (2, -0.3) -- (2, -0.4);
		\draw (4, -0.3) -- (4, -0.4);
		\draw (5, -0.3) -- (5, -0.4);
		\draw (7, -0.3) -- (7, -0.4);
		\draw (8, -0.3) -- (8, -0.4);
		\draw (9, -0.3) -- (9, -0.4);
		\draw (13, -0.3) -- (13, -0.4);
		\node at (1, -0.4) [anchor=north] {$D_1$};
		\node at (3, -0.4) [anchor=north] {$D_2$};
		\node at (4.5, -0.4) [anchor=north] {$D_3$};
		\node at (6, -0.4) [anchor=north] {$D_4$};
		\node at (7.5, -0.4) [anchor=north] {$D_5$};
		\node at (8.5, -0.4) [anchor=north] {$D_6$};
		\node at (11, -0.4) [anchor=north] {$D_7$};
	\end{tikzpicture}
    \caption{Illustration of four overlapping STEPP subpopulations,
    $S_1,\ldots,S_4$, and the corresponding elementary disjoint regions, $D_1,\ldots,D_7$. The shaded regions indicate overlap among STEPP subpopulations; darker shading identifies a region shared by more than two subpopulations.}
	\label{fig020}
 \end{figure}
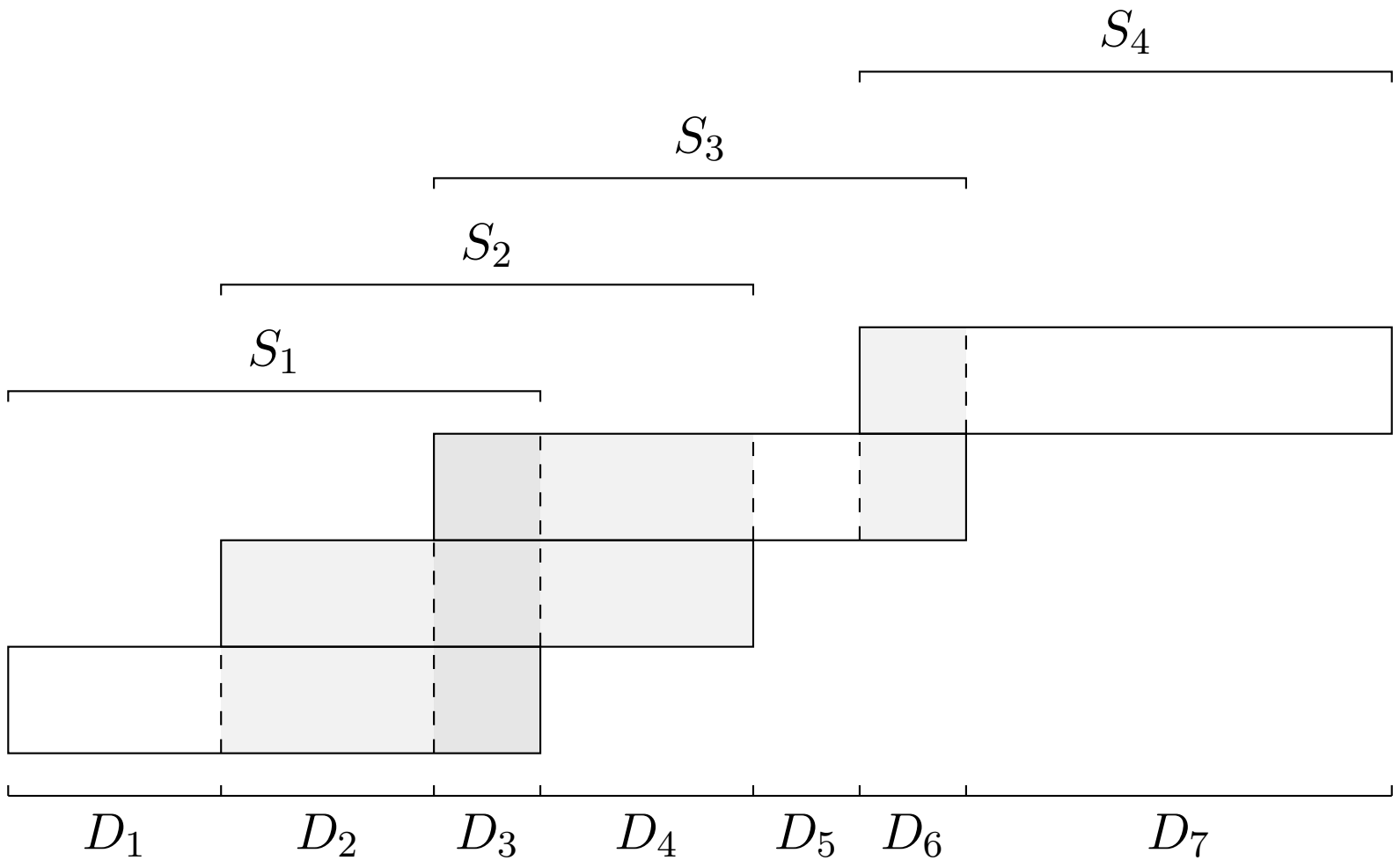

The collection of overlapping subpopulations induces a partition into elementary disjoint regions, denoted by $D_1,\ldots,D_K$. Two individuals belong to the same elementary region if and only if they share the same membership across the $S_1,\ldots,S_m$ subpopulations. Figure~\ref{fig020} illustrates a possible configuration for four overlapping subpopulations. In this way, the resulting regions $D_1,\ldots,D_K$ are mutually disjoint, while each original STEPP subpopulation $S_j$ can be reconstructed as the union of the elementary regions contained within it. 

The B-STEPP framework builds on this elementary partition by taking the $D_k$ regions as the basic units of the probabilistic model. Posterior inference is first performed at the elementary-region level and subsequently aggregated to reconstruct the original STEPP subpopulations $S_j$. Since different STEPP subpopulations share some of the same subjects, their posterior distributions are jointly dependent by construction. This provides a direct probabilistic representation of the dependence induced by the sliding-window design and, consequently, allows treatment-effect
heterogeneity to be investigated through the resulting joint posterior distribution. Note that this is in contrast with relying on asymptotic or permutation-based inferential procedures as the ones exploited in the standard frequentist STEPP methodology.

\subsection{Bayesian model for the elementary subsets}
\label{bayesian_elementary}

For each elementary region $D_k$, $k=1,\ldots,K$, and treatment group $z\in\{0,1\}$, let $n_{zk}$ denote the number of individuals assigned to treatment $z$ within $D_k$, and define the corresponding number of observed events as

$$
Y_{zk}=\sum_{i:Z_i=z,\;i\in D_k}Y_i.
$$

Let $p_{zk}$ denote the probability of the event within elementary region $D_k$ under treatment $z$. Conditionally on $p_{zk}$ and $n_{zk}$, we assume

$$
Y_{zk}\mid p_{zk},n_{zk}
\sim \mathrm{Binomial}(n_{zk},p_{zk}).
$$

The elementary-region risks are assigned independent symmetric Beta prior distributions,

$$
p_{zk}\sim\mathrm{Beta}(\lambda,\lambda),
$$

where $\lambda>0$ controls the amount of prior information assigned to the outcome within each elementary region. The same prior specification is used for the treatment and control groups. Importantly, $\lambda$ is not introduced as an additional tuning parameter, but is determined by the smoothing parameters of the original STEPP design, as described in Section~\ref{design_prior}.

By Beta--Binomial conjugacy, after observing $Y_{zk}=y_{zk}$, the posterior distribution is

\begin{equation}
p_{zk}\mid Y_{zk}=y_{zk},n_{zk}
\sim
\mathrm{Beta}
\left(
\lambda+y_{zk},
\lambda+n_{zk}-y_{zk}
\right).
\label{eq:elementary_posterior}
\end{equation}

Thus, inference for the elementary-region risks is available in closed form and does not require iterative model fitting or MCMC. For posterior inference of functions of the observed data one may simply generate data from the conjugate Beta-Binomial model. The $D_k$ are modeled as independent elementary components; dependence among the original overlapping STEPP subpopulations is subsequently induced by their sharing of these components in the reconstruction step, as described in Section \ref{reconstruction}
.

\subsection{Design-calibrated prior}
\label{design_prior}

A central feature of B-STEPP is a prior specification that leverages the original sliding-window design of STEPP \cite{bonetti2000graphical,bonetti2004patterns}. The prior information is calibrated according to the degree of overlap between consecutive subpopulations, directly linking the Bayesian specification to the STEPP smoothing parameters. As increasing overlap produces a finer representation of the STEPP subpopulations, this calibration adjusts the prior contribution accordingly, avoiding an artificial increase in prior information induced solely by the design.

Indeed, a natural non-informative prior for a binomial event probability is the uniform ($\mathrm{Beta}(1,1)$) distribution. If each STEPP subpopulation $S_j$ were analyzed directly, this prior could therefore be assigned to the corresponding subpopulation-specific event probability. In B-STEPP, however, inference is performed on the elementary regions $D_k$ and then aggregated to reconstruct each $S_j$. Assigning a separate $\mathrm{Beta}(1,1)$ prior to every elementary-region probability would replicate the same amount of prior information across all the components entering a given STEPP subpopulation. Since increasing the overlap produces a finer elementary partition, the total prior contribution to the reconstructed subpopulation would then increase mechanically with the granularity of the STEPP design, potentially giving excessive weight to the prior relative to the observed data. The practical consequences of this accumulation of prior information, and its dependence on the degree of overlap, are investigated in the simulation studies.

As an alternative, we let the STEPP design itself determine the amount of prior information assigned to each elementary region. Recall that each STEPP subpopulation contains $r_2$ subjects, while moving from one subpopulation to the next introduces $r_2-r_1$ new subjects. The
fraction $\lambda = \frac{r_2-r_1}{r_2}$ thus represents the (approximate) proportion of new subjects introduced when sliding from one STEPP subpopulation to the next. We use this design-based quantity to regulate the amount of prior information assigned to each elementary region and let $p_{zk}\sim\mathrm{Beta (\lambda,\lambda)}$.

Note that this corresponds to $\mathbb{E}(p_{zk}) = 1/2$ and $\text{Var}(p_{zk}) = \frac{1}{4(2\lambda + 1)}$, where $\lambda \in (0,1]$. Note also that $\text{Var}(p_{zk})$ is a decreasing function of $\lambda$ ranging from 0.25 when $\lambda \to 0$ to 1/12 when $\lambda = 1$.

This construction thus embeds the STEPP design directly into the Bayesian specification, allowing the prior contribution to adapt to the degree of overlap underlying the analysis. In the absence of overlap, $r_1=0$ and $\lambda=1$, so that the $\mathrm{Beta}(1,1)$ prior is recovered. As the overlap increases(i.e. $\lambda$ decreases), the elementary partition becomes more granular accordingly reducing the prior contribution assigned to each elementary component through a larger prior variance. Importantly, this scaling is entirely determined by the smoothing parameters already required to construct the STEPP subpopulations and does not introduce an additional tuning parameter.

The proposed scaling provides a direct way of adapting the amount of
prior information to the STEPP design. As the overlap increases,
$\lambda$ decreases proportionally to the fraction of new subjects
introduced by each successive window, thereby reducing the prior
effective sample size assigned to each elementary component as the
partition becomes finer. As shown in the simulation studies, this
simple design-based rule results in stable estimation performance
across a broad range of overlap configurations.

In addition to this general behavior, there is an important special case. If $r_1$ and $r_2$ satisfy

\[
\frac{r_1}{r_2}
=
1-\frac{1}{L},
\qquad
L=2,3,\ldots,
\]

then the STEPP configuration exhibits an exact theoretical calibration property. Specifically, $\lambda = 1/L$ and the prior information contributed by the elementary components is exactly calibrated, in relative terms, to the reference prior information associated with a direct analysis of the complete STEPP subpopulation under a $\mathrm{Beta}(1,1)$ prior.

This calibration translates into an exact result for the posterior mean. When the elementary-region posterior means are aggregated according to their relative sample sizes, and under exact
treatment-allocation balance within the elementary regions, the
resulting posterior mean coincides with that obtained by analyzing the complete STEPP subpopulation directly under a $\mathrm{Beta}(1,1)$ prior. Thus, for this sequence of regular overlap configurations, the proposed prior and reconstruction rule reproduce the direct-window posterior mean exactly.

For overlap ratios lying between two consecutive regular configurations, this equality is generally no longer exact. The departure from the corresponding direct-window posterior mean can
be characterized and bounded between consecutive regular points,
providing a theoretical description of the behavior of the proposed
scaling away from the exact-calibration configurations. Note also that, as the degree of overlap decreases, the elementary partition becomes progressively less granular, with fewer and larger components
contributing to each STEPP subpopulation. Accordingly, $\lambda$
increases and the proposed rule applies a progressively milder scaling of the reference prior, so that the amount of prior information assigned to each elementary component remains directly linked to the degree of fragmentation induced by the STEPP design.

Overall, the proposed design-calibrated prior provides a principled way to regulate the prior contribution according to the STEPP overlap structure, without introducing additional tuning parameters. The theoretical calibration properties and the finite-sample results jointly support the proposed scaling across the range of STEPP designs considered. Formal results and proofs, together with additional simulation studies, are provided in the Supplementary Material.

\subsection{Posterior inference}
\label{reconstruction}
\label{hte_inference}

Posterior inference for the original STEPP subpopulations is obtained by aggregating the elementary-region risks according to their relative contribution to each subpopulation. Let $n_k$ denote the total number of individuals in elementary region $D_k$, irrespective of treatment assignment. For each STEPP subpopulation $S_j$, define the reconstruction weights as

$$
w_{jk}=\frac{n_k}{n_j},
$$

for each $D_k\subseteq S_j$, where $n_j=\sum_{k:D_k\subseteq S_j}n_k$ denotes the total number of subjects in $S_j$. Hence, the weights are determined exclusively by the STEPP partition and are common to the treatment and control groups.

For each draw from the posterior Beta distribution, the event probability in subpopulation $S_j$ under treatment $z$ is reconstructed as

\begin{equation}
p_{z,S_j}
=
\sum_{k:D_k\subseteq S_j} w_{jk}p_{zk},
\qquad z\in\{0,1\}.
\label{eq:reconstruction}
\end{equation}

Thus, posterior draws for $p_{z,S_j}$ are obtained directly by applying the same deterministic reconstruction to the corresponding posterior draws of the elementary-region probabilities, and no additional probabilistic model is introduced at the $S_j$ level.

An important consequence of this construction is that the dependence among overlapping STEPP subpopulations is accounted for automatically. If two subpopulations share one or more elementary regions, the same posterior draws of the corresponding $p_{zk}$ enter both reconstructions. Their posterior distributions are therefore dependent, with the dependence structure determined directly by the overlap induced by the very STEPP design. This provides a joint posterior representation of the event probabilities across all STEPP subpopulations.

Once the treatment-specific posterior distributions for the STEPP
subpopulations have been reconstructed, posterior inference on treatment effects follows directly. For each subpopulation $S_j$, we define the treatment effect on the risk-difference scale as

\begin{equation}
\Delta_j
=
p_{1,S_j}-p_{0,S_j},
\qquad j=1,\ldots,m.
\label{eq:delta_stepp}
\end{equation}

Posterior draws of $\Delta_j$ are obtained by taking, for each draw, the difference between the reconstructed treatment- and control-specific risks. We use the posterior mean as point estimator and the $2.5$th and $97.5$th posterior percentiles to construct $95\%$ credible intervals. Plotting these posterior summaries against the median value of $\tilde X$ within each subpopulation yields the B-STEPP treatment-effect pattern plot.

Beyond estimation of the treatment-effect curve, the joint posterior
distribution allows treatment-effect heterogeneity to be assessed
probabilistically. Let $\delta_k$ denote the treatment effect in
elementary region $D_k$. The treatment effect in the $j$th STEPP
subpopulation $S_j$ and in the overall study population are reconstructed as

\[
\Delta_j
=
\sum_{k=1}^{K} w_{jk}\delta_k,
\qquad
\Delta_{\mathrm{ALL}}
=
\sum_{k=1}^{K} w_k^{\mathrm{ALL}}\delta_k,
\]

where $w_{jk}$ are the reconstruction weights for subpopulation $S_j$
and $w_k^{\mathrm{ALL}}$ are the corresponding weights for the overall study population $w_k^{\mathrm{ALL}}=\frac{|D_k|}{n}$.

For each STEPP subpopulation, we define the local departure from the
overall treatment effect as

\[
T_j
=
\Delta_j-\Delta_{\mathrm{ALL}},
\qquad j=1,\ldots,m.
\]

The posterior distribution of $T_j$ quantifies the magnitude and
uncertainty of the local departure from the overall treatment effect.
Posterior tail probabilities such as $P(T_j>0\mid Y)$ and $P(T_j<0\mid Y)$ provide direct marginal probabilistic statements about the
direction of this departure, while credible intervals summarize its
uncertainty.

In analogy to the standard STEPP methodology \cite{bonetti2004patterns}, a global measure of treatment-effect heterogeneity is obtained from the largest absolute departure across the STEPP subpopulations,

\begin{equation}
T_{\max}
=
\max_{j=1,\ldots,m}
\left|
\Delta_j-\Delta_{\mathrm{ALL}}
\right|.
\label{eq:tmax}
\end{equation}

Equivalently,

\[
T_{\max}
=
\max_{j=1,\ldots,m}
\left|
\sum_{k=1}^{K}
\left(w_{jk}-w_k^{\mathrm{ALL}}\right)\delta_k
\right|.
\]

Thus, $T_{\max}$ quantifies the variation in the treatment-effect profile relative to its overall level. Its posterior distribution is estimated directly from the posterior samples, and accounts for the dependence induced by the overlapping STEPP subpopulations.

For any clinically relevant threshold $\gamma>0$, $P(T_{\max}<\gamma\mid Y)$ is the posterior probability that all subpopulation-specific treatment effects differ from the overall treatment effect by less than $\gamma$ in absolute value. Equivalently, $P(T_{\max}>\gamma\mid Y)
=
1-P(T_{\max}<\gamma\mid Y)$ is the posterior probability that at least one STEPP subpopulation differs from the overall treatment effect by more than $\gamma$. Importantly, this provides a direct assessment of treatment-effect heterogeneity relative to thresholds that are meaningful on the treatment-effect scale.

The posterior distribution of $T_{\max}$ can also be summarized through a lower probabilistic bound. For a credibility level $1-\alpha$, set

\[
P(T_{\max}>L_{1-\alpha}\mid Y)
=
1-\alpha,
\]

so that $L_{1-\alpha} = q_{\alpha}(T_{\max}\mid Y)$ denotes the $\alpha$ posterior quantile, or the $(1-\alpha)$ posterior lower bound for the maximum absolute departure from the overall treatment effect. For example, $L_{0.95}=q_{0.05}(T_{\max}\mid Y)$ is the magnitude exceeded by $T_{\max}$ with 95\% posterior probability. Together with the B-STEPP plot and the local $T_j$ summaries, these quantities provide probabilistic summaries of the pattern and magnitude of treatment-effect heterogeneity.

\section{Simulation studies}
\label{simulation}

To evaluate the finite-sample performance of the proposed B-STEPP framework, we conducted a series of simulation studies addressing three complementary aspects of the methodology. First, we investigated the behavior of the design-calibrated prior and the reconstruction procedure under different degrees of overlap. Second, we evaluated the ability of B-STEPP to estimate different patterns of treatment-effect heterogeneity and compared its performance with analyses based on disjoint subpopulations. Finally, we compared B-STEPP with the standard frequentist STEPP approach, with respect to both inferential performance and computational efficiency.

Across the simulation studies, we considered three treatment-effect
patterns over the continuous covariate: a constant treatment effect, a smoothly varying treatment effect characterized by a gradual localized increase in treatment benefit, and a more sharply varying pattern in which the additional treatment benefit was concentrated within a more clearly delimited region of the covariate range. These scenarios are referred to throughout as Constant, Smooth, and Sharp, respectively. The corresponding data-generating equations and parameter values are reported in the Supplementary Material.

\subsection{Prior calibration and reconstruction}
\label{sim_prior}

The first study investigated the finite-sample behavior of the design-calibrated prior as the overlap, and consequently the granularity of the elementary partition, increases. We compared our proposed specification with a naive B-STEPP implementation assigning an independent $\mathrm{Beta}(1,1)$ prior to each elementary region, as well as with a direct $\mathrm{Beta}(1,1)$ analysis of each complete STEPP subpopulation. We generated two-arm randomized trials of $n=600$ individuals with equal treatment allocation and binary outcomes according to
\[
Y_i\mid Z_i,X_i
\sim
\mathrm{Bernoulli}\{p_{Z_i}(X_i)\},
\]
using the treatment-effect scenarios described above. In the primary simulation, the STEPP subpopulation size was fixed at $r_2=120$, while the overlap ratio $r_1/r_2$ was varied over $1/3$, $1/2$, $2/3$, $3/4$, and $4/5$. We additionally examined sensitivity to STEPP window size by repeating the comparison over $r_2=60,90,120,$ and $150$. For each configuration, 200 datasets were generated.

Three analyses were performed: B-STEPP with independent $\mathrm{Beta}(1,1)$ priors on the elementary regions (BSTEPP-Beta11); B-STEPP with the proposed design-calibrated prior,
\[
p_{zk}\sim\mathrm{Beta}(\lambda,\lambda),
\qquad
\lambda=\frac{r_2-r_1}{r_2};
\]
and direct analysis of each complete STEPP subpopulation under a
$\mathrm{Beta}(1,1)$ prior (DirectWindow-Beta11), used as a benchmark that does not model the posterior dependence correctly, as it produces independent estimates across overlapping subpopulations. Performance was evaluated in terms of bias, empirical coverage of the $95\%$ credible intervals, posterior variance, and root mean squared error (RMSE).

\begin{table}[]
\centering
\caption{Bias, empirical $95\%$ coverage, and mean posterior variance in the constant-effect scenario for the considered overlap configurations with $r_2=120$.}
\label{tab:prior_calibration}
\resizebox{\textwidth}{!}{
\begin{tabular}{cccccccccc}
\hline
$r_1/r_2$
& \multicolumn{3}{c}{Bias}
& \multicolumn{3}{c}{Coverage}
& \multicolumn{3}{c}{Posterior variance} \\
\cline{2-4}\cline{5-7}\cline{8-10}
& Beta11 & Design & Direct
& Beta11 & Design & Direct
& Beta11 & Design & Direct \\
\hline
$1/3$
& 0.0284 & 0.0192 & 0.0101
& 0.941 & 0.943 & 0.946
& 0.00573 & 0.00579 & 0.00608 \\

$1/2$
& 0.0217 & 0.0110 & 0.0107
& 0.954 & 0.951 & 0.952
& 0.00587 & 0.00594 & 0.00608 \\

$2/3$
& 0.0316 & 0.0106 & 0.0103
& 0.946 & 0.945 & 0.953
& 0.00567 & 0.00578 & 0.00607 \\

$3/4$
& 0.0418 & 0.0112 & 0.0106
& 0.934 & 0.939 & 0.953
& 0.00550 & 0.00565 & 0.00608 \\

$4/5$
& 0.0512 & 0.0114 & 0.0106
& 0.917 & 0.936 & 0.958
& 0.00533 & 0.00550 & 0.00607 \\
\hline
\end{tabular}
}
\end{table}

Table~\ref{tab:prior_calibration} illustrates this behavior in the
constant-effect scenario. At the regular configurations, the bias of the design-calibrated estimator remained approximately stable as the overlap increased and closely tracked that of the direct-window benchmark. In contrast, the bias of BSTEPP-Beta11 increased progressively with increasing overlap, with the separation from the other two approaches becoming most pronounced at the highest overlap levels.

Notably, the reduction in bias obtained through design calibration was not accompanied by poorer interval calibration. Coverage remained close to the nominal level over most of the considered designs, with some deterioration at the highest overlap ratios, which was more pronounced for the naive specification. Similar patterns were observed under the heterogeneous scenarios. The posterior-variance results further showed that the improved bias behavior of the design-calibrated specification was not obtained by inflating posterior
uncertainty. The improvement was also reflected in RMSE, with the
design-calibrated estimator remaining close to the direct-window benchmark and outperforming the naive specification at high overlap. Thus, design calibration substantially corrected the increasing bias of the naive specification without introducing additional posterior variability, with a moderately smaller posterior variance than the direct-window benchmark at the highest overlap levels.

To further examine the effect of elementary-region granularity, we repeated the bias comparison over STEPP window sizes $r_2=60,90,120,$ and $150$. Table~\ref{tab:prior_r2_sensitivity} reports the results for the constant-effect scenario at the higher-overlap configurations.

\begin{table}[]
\centering
\caption{Sensitivity of posterior-mean bias to STEPP window size at higher overlap levels in the constant-effect scenario.}
\label{tab:prior_r2_sensitivity}
\begin{tabular}{ccccc}
\hline
$r_1/r_2$ & $r_2$
& Beta11 & Design & Direct \\
\hline

$2/3$
& 60  & 0.0603 & 0.0227 & 0.0214 \\
& 90  & 0.0419 & 0.0150 & 0.0144 \\
& 120 & 0.0316 & 0.0106 & 0.0103 \\
& 150 & 0.0253 & 0.0082 & 0.0081 \\
\hline

$\approx 3/4$
& 60  & 0.0765 & 0.0227 & 0.0213 \\
& 90  & 0.0769 & 0.0299 & 0.0141 \\
& 120 & 0.0418 & 0.0112 & 0.0106 \\
& 150 & 0.0467 & 0.0172 & 0.0080 \\
\hline

$4/5$
& 60  & 0.0917 & 0.0232 & 0.0214 \\
& 90  & 0.0659 & 0.0153 & 0.0141 \\
& 120 & 0.0512 & 0.0114 & 0.0106 \\
& 150 & 0.0417 & 0.0089 & 0.0082 \\
\hline
\end{tabular}

\vspace{0.4em}
\begin{minipage}{0.88\textwidth}
\footnotesize
For the approximately $3/4$ configurations, $r_1/r_2=0.750$ for
$r_2=60$ and $120$, whereas integer-valued $r_1$ gives ratios of
0.756 and 0.753 for $r_2=90$ and $150$, respectively.
\end{minipage}
\end{table}

The analysis showed that the difference between the naive
elementary-region prior and the direct-window benchmark became increasingly pronounced for smaller STEPP window sizes and higher overlap. In contrast, the design-calibrated estimator remained close to the direct-window benchmark across window sizes at the regular configurations, indicating that the additional bias induced by assigning a full $\mathrm{Beta}(1,1)$ prior to each elementary region becomes more consequential as the partition becomes finer. The approximately $3/4$ configurations further illustrate the distinction between exact and off-grid calibration: agreement with the direct-window benchmark was closer when the regular ratio was attained exactly, whereas larger discrepancies were observed for the nearby off-grid configurations. These findings are consistent with the theoretical distinction between exact calibration at the regular design points and approximate calibration away from them.

Overall, these results show that assigning a full $\mathrm{Beta}(1,1)$ prior independently to each elementary region makes posterior inference increasingly sensitive to the granularity induced by the STEPP design. Scaling the prior according to the overlap substantially corrects this effect: posterior-mean bias remains stable as the partition becomes finer and closely follows the direct-window benchmark, without inflating posterior uncertainty. The sensitivity analysis across window sizes further showed that this advantage becomes more pronounced for smaller $r_2$, particularly at high overlap. Coverage remains broadly comparable across methods at low and moderate overlap and favors the design-calibrated specification over the naive approach at the highest overlap levels. These finite-sample findings are consistent with the theoretical calibration properties established in Section~\ref{design_prior}. Additional results on RMSE, interval width, and reconstruction accuracy are reported in the Supplementary Material, together with simulations under a broader range of STEPP designs, including choices of $r_1$ and $r_2$ away from the exact-calibration configurations.

Finally, note again that even if the results of the "Direct" method are comparable to the ones of our calibrated model, the former does not allow for correct joint posterior inference and dependence modelling. The implications of this dependence for
uncertainty quantification and treatment-effect heterogeneity assessment are further examined in additional analyses reported in the Supplementary Material.

\subsection{Estimation of treatment-effect heterogeneity}
\label{sim_hte}

The second study investigated the gain from using overlapping subpopulations rather than a conventional partition into disjoint subgroups. The comparison was designed to isolate the trade-off between the granularity with which treatment-effect heterogeneity can be examined and the precision of the corresponding subgroup estimates. We additionally evaluated the ability of the global heterogeneity measure $T_{\max}$ to quantify clinically relevant departures from the overall treatment effect.

For each STEPP configuration, B-STEPP was compared with two disjoint
analyses. In the first (Disjoint-coarse), the covariate was partitioned into groups with approximately the same size as a STEPP subpopulation. This preserves a comparable amount of information per subgroup but necessarily produces fewer treatment-effect estimates. In the second (Disjoint-fine), the number of disjoint groups was set equal to the number of STEPP subpopulations. This provides comparable granularity, but partitions the sample into substantially smaller groups. Independent $\mathrm{Beta}(1,1)$ priors were used for the event probabilities within each disjoint subgroup, whereas B-STEPP used the design-calibrated prior introduced in Section~\ref{design_prior}. For each method, performance was evaluated relative to the true average treatment effect within its corresponding subpopulation.

\begin{table}[]
\centering
\caption{Comparison of B-STEPP and disjoint subgroup analyses under the smooth treatment-effect scenario. Disjoint-coarse preserves approximately the STEPP subpopulation size, whereas Disjoint-fine preserves approximately the number of subpopulations.}
\label{tab:sim_disjoint}
\resizebox{\textwidth}{!}{
\begin{tabular}{llrrrrrr}
\hline
$r_1/r_2$ & Method & No. groups & Mean $n$ & MAE & RMSE &
Coverage & Mean CI width \\
\hline
$1/3$
& B-STEPP          & 7  & 120 & 0.0627 & 0.0786 & 0.945 & 0.301 \\
& Disjoint-coarse  & 5  & 120 & 0.0619 & 0.0780 & 0.952 & 0.311 \\
& Disjoint-fine    & 7  & 86  & 0.0727 & 0.0907 & 0.950 & 0.356 \\
\hline
$2/3$
& B-STEPP          & 13 & 120 & 0.0627 & 0.0787 & 0.945 & 0.301 \\
& Disjoint-coarse  & 5  & 120 & 0.0619 & 0.0780 & 0.952 & 0.311 \\
& Disjoint-fine    & 13 & 46  & 0.1003 & 0.1248 & 0.951 & 0.485 \\
\hline
\end{tabular}
}
\end{table}

Table~\ref{tab:sim_disjoint} illustrates the two sides of the granularity--precision trade-off. When subgroup size was preserved,
Disjoint-coarse achieved essentially the same estimation accuracy as B-STEPP, but provided substantially fewer treatment-effect estimates. For example, at $r_1/r_2=2/3$, B-STEPP produced 13 overlapping subpopulations of size 120, compared with only 5 similarly sized disjoint subgroups, with nearly identical RMSE (0.0787 versus 0.0780).

Conversely, when the disjoint partition was refined to match the granularity of B-STEPP, the resulting reduction in subgroup size produced a substantial loss of precision. At $r_1/r_2=2/3$, both approaches provided 13 subpopulation estimates, but the mean subgroup size decreased from 120 under B-STEPP to 46 under Disjoint-fine. Consequently, RMSE increased from 0.0787 to 0.1248 and mean credible-interval width from 0.301 to 0.485, while empirical coverage remained similar.

These results illustrate the principal advantage of overlapping
subpopulations for the estimation of treatment-effect heterogeneity. A disjoint analysis can preserve either subgroup size or granularity, but increasing one necessarily reduces the other. By reusing observations across adjacent subpopulations, B-STEPP provides a finer characterization of subgroup treatment effects while retaining the precision associated with larger subpopulations.

Finally, we evaluated the ability of the global heterogeneity measure
$T_{\max}$ to quantify clinically relevant departures from the overall treatment effect. For this analysis, the same general treatment-effect patterns were retained, with a different parameterization used for the heterogeneous scenarios to represent alternative degrees and shapes of treatment-effect variation. Rather than defining a universal threshold for the presence of treatment-effect heterogeneity, we considered a set of clinically relevant thresholds $c$ and estimated from the posterior draws the quantity
\[
P(T_{\max}>c\mid Y),
\]
or the posterior probability that at least one subpopulation treatment effect differs from the overall treatment effect by more than $c$. We considered $c=0.15$, $0.20$, $0.25$, and $0.30$ under the constant, smooth, and sharp treatment-effect scenarios.

\begin{table}[]
\centering
\caption{Mean posterior probability $P(T_{\max}>c\mid Y)$ across
simulated datasets for different clinically relevant thresholds $c$.
Results are reported under constant, smooth, and sharp treatment-effect patterns and two STEPP overlap configurations.}
\label{tab:sim_global_hte}
\begin{tabular}{cccccccc}
\hline
& \multicolumn{3}{c}{$r_1/r_2=1/3$}
& \multicolumn{3}{c}{$r_1/r_2=2/3$} \\
\cline{2-4}\cline{5-7}
$c$
& Constant & Smooth & Sharp
& Constant & Smooth & Sharp \\
\hline
0.15 & 0.548 & 0.973 & 0.994 & 0.691 & 0.991 & 0.998 \\
0.20 & 0.216 & 0.885 & 0.957 & 0.321 & 0.944 & 0.981 \\
0.25 & 0.057 & 0.705 & 0.849 & 0.096 & 0.819 & 0.911 \\
0.30 & 0.011 & 0.466 & 0.658 & 0.019 & 0.604 & 0.757 \\
\hline
\end{tabular}
\end{table}

As shown in Table~\ref{tab:sim_global_hte}, the posterior probability
of clinically relevant heterogeneity decreased rapidly with increasing $c$ under the constant-effect scenario, whereas substantially larger probabilities were retained under the heterogeneous scenarios. The separation was particularly pronounced for larger departures. For example, at $c=0.25$, the mean posterior probability was $0.057$ under the constant-effect scenario, compared with $0.705$ and $0.849$ under the smooth and sharp scenarios, respectively, for $r_1/r_2=1/3$. The corresponding probabilities for $r_1/r_2=2/3$ were $0.096$, $0.819$, and $0.911$. Thus, $T_{\max}$ provided increasing evidence for clinically meaningful heterogeneity when substantial departures from the overall treatment effect were present, while large departures received little posterior support under a constant treatment effect. Additional simulations examining the behavior of posterior summaries of $T_{\max}$ over progressively increasing degrees of true heterogeneity are reported in the Supplementary Material. 

\subsection{Comparison with frequentist STEPP}

The third study compared B-STEPP with frequentist STEPP in
terms of estimation accuracy, quantified by the bias and RMSE of the estimated treatment effects relative to the true subpopulation-specific treatment effects, as well as uncertainty quantification and computational efficiency. Both methods were applied to the same overlapping subpopulations and therefore targeted the same subpopulation-specific treatment effects.

Table~\ref{tab:bstepp_stepp} reports bias, root mean squared error (RMSE), empirical coverage of the 95\% intervals, and average interval width across treatment-effect scenarios and selected overlap configurations. Results for the complete set of overlap configurations are reported in the Supplementary Material.

\begin{table}[H]
\centering
\caption{Comparison of B-STEPP and frequentist STEPP across
treatment-effect scenarios and selected overlap configurations.
B and F denote B-STEPP and frequentist STEPP, respectively.}
\label{tab:bstepp_stepp}
\resizebox{\textwidth}{!}{
\begin{tabular}{ccrrrrrrrr}
\hline
Scenario & $r_1/r_2$
& Bias$_B$ & Bias$_F$
& RMSE$_B$ & RMSE$_F$
& Coverage$_B$ & Coverage$_F$
& Width$_B$ & Width$_F$ \\
\hline
Constant & 1/4 & 0.024 & $<0.001$ & 0.083 & 0.085 & 0.944 & 0.941 & 0.313 & 0.329 \\
Constant & 1/3 & 0.019 & $<0.001$ & 0.078 & 0.080 & 0.946 & 0.939 & 0.297 & 0.309 \\
Constant & 2/3 & 0.009 & $<0.001$ & 0.076 & 0.076 & 0.947 & 0.945 & 0.287 & 0.291 \\
Constant & 4/5 & 0.007 & $<0.001$ & 0.077 & 0.077 & 0.947 & 0.945 & 0.289 & 0.291 \\
\hline
Smooth   & 1/4 & 0.024 & $<0.001$ & 0.084 & 0.086 & 0.947 & 0.945 & 0.318 & 0.335 \\
Smooth   & 1/3 & 0.019 & $<0.001$ & 0.079 & 0.080 & 0.947 & 0.946 & 0.302 & 0.316 \\
Smooth   & 2/3 & 0.009 & $<0.001$ & 0.076 & 0.077 & 0.948 & 0.947 & 0.292 & 0.297 \\
Smooth   & 4/5 & 0.007 & $<0.001$ & 0.077 & 0.078 & 0.948 & 0.947 & 0.294 & 0.296 \\
\hline
Sharp    & 1/4 & 0.024 & $<0.001$ & 0.085 & 0.087 & 0.946 & 0.945 & 0.321 & 0.338 \\
Sharp    & 1/3 & 0.019 & $<0.001$ & 0.080 & 0.082 & 0.946 & 0.945 & 0.304 & 0.318 \\
Sharp    & 2/3 & 0.009 & $<0.001$ & 0.078 & 0.078 & 0.947 & 0.946 & 0.294 & 0.299 \\
Sharp    & 4/5 & 0.007 & $<0.001$ & 0.079 & 0.079 & 0.947 & 0.946 & 0.296 & 0.298 \\
\hline
\end{tabular}
}
\end{table}

Frequentist STEPP was essentially unbiased, whereas B-STEPP exhibited
a small regularization bias that decreased with increasing overlap.
This was accompanied by reduced variability: B-STEPP generally showed
slightly lower RMSE and consistently narrower intervals, while empirical coverage remained close to the nominal 95\% level for both methods. Overall, these results indicate a favorable bias--variance trade-off induced by the Bayesian regularization.

For pointwise estimation alone, both approaches had negligible and
similar computational costs. The main computational difference arises
when global inference is considered: frequentist STEPP relies on
permutation inference, whereas B-STEPP obtains the corresponding global posterior summaries directly from very fast posterior draws. We therefore performed an additional computational benchmark using $r_1=100$ and $r_2=300$. B-STEPP used 10,000 posterior draws and frequentist STEPP used 2,500 permutations. Construction of the common STEPP subpopulations was excluded from both method-specific timings.

\begin{table}[H]
\centering
\caption{Computational benchmark for B-STEPP and permutation-based
frequentist STEPP. The runtime ratio is the frequentist STEPP runtime
divided by the B-STEPP runtime.}
\label{tab:bstepp_stepp_runtime}
\begin{tabular}{rrrrr}
\hline
$N$ & Subpopulations & B-STEPP (s) & STEPP (s) & Runtime ratio \\
\hline
600     & 3   & 0.009  & 7.909    & 879 \\
5,000   & 25  & 0.080  & 61.838   & 773 \\
50,000  & 250 & 3.261  & 1168.852 & 358 \\
100,000 & 500 & 13.025 & 3354.218 & 258 \\
\hline
\end{tabular}
\end{table}

The computational advantage was substantial once permutation inference was included. At $N=50{,}000$, B-STEPP required approximately 3.3 seconds compared with 19.5 minutes for frequentist STEPP; at $N=100{,}000$, the corresponding times were approximately 13 seconds and 55.9 minutes. B-STEPP therefore remained more than two orders of magnitude faster at the largest sample size considered. This computational advantage may be particularly relevant in large studies, such as observational analyses based on electronic health records, as well as in sensitivity analyses requiring repeated evaluation across multiple STEPP designs or analysis specifications.

Overall, B-STEPP provided estimation accuracy and coverage comparable to frequentist STEPP, with very slightly narrower intervals and a favorable bias--variance trade-off, while offering a substantial computational advantage for global inference.

\section{Application}
\label{applications}

We applied B-STEPP to data from the Aspirin/Folate Polyp Prevention Study, a randomized, double-blind, placebo-controlled trial evaluating aspirin and folic acid for the prevention of recurrent colorectal adenomas among individuals with a recent history of colorectal adenomas. For the present analysis, we focused on the comparison of 81 mg/day aspirin with placebo, with adenoma recurrence assessed at follow-up colonoscopy \cite{baron2003randomized}. These data have previously been used to investigate treatment-effect heterogeneity with the frequentist STEPP methodology \cite{yip2016subpopulation}, providing a natural setting in which to illustrate the posterior characterization of heterogeneity offered by B-STEPP. The data are publicly available in the \texttt{stepp} R package as the \texttt{aspirin} dataset.

We first divide the population into $m=10$ overlapping subpopulations
with respect to age using the standard sliding-window approach, setting $r_1=30$ and $r_2=100$. The resulting STEPP configuration induces $K=19$ disjoint elementary regions $D_1,\ldots,D_{19}$.

Following the B-STEPP formulation introduced in Section~\ref{bstepp},
the outcome is modeled separately within each elementary region and
treatment arm. Since the endpoint is binary, for $z\in\{0,1\}$ and
$k=1,\ldots,19$, we assume
\[
Y_i \mid (Z_i=z,\, i\in D_k),\, p_{zk}
\sim \mathrm{Bernoulli}(p_{zk}),
\]
with the design-calibrated prior $p_{zk}\sim \mathrm{Beta}(\lambda,\lambda)$, with $\lambda=(r_2-r_1)/r_2.$ For the primary STEPP configuration $(r_1,r_2)=(30,100)$ one has $\lambda=0.70$.

By Beta--Binomial conjugacy, the posterior distribution of the risk in each elementary region is available in closed form. If $y_{zk}$ and $n_{zk}$ denote, respectively, the number of observed adenomas and the number of individuals in treatment arm $z$ and elementary region $D_k$, then
\[
p_{zk}\mid Y
\sim
\mathrm{Beta}
\left(
\lambda+y_{zk},
\lambda+n_{zk}-y_{zk}
\right).
\]

\begin{figure}[]
        \centering
        \includegraphics[width=0.8\linewidth]{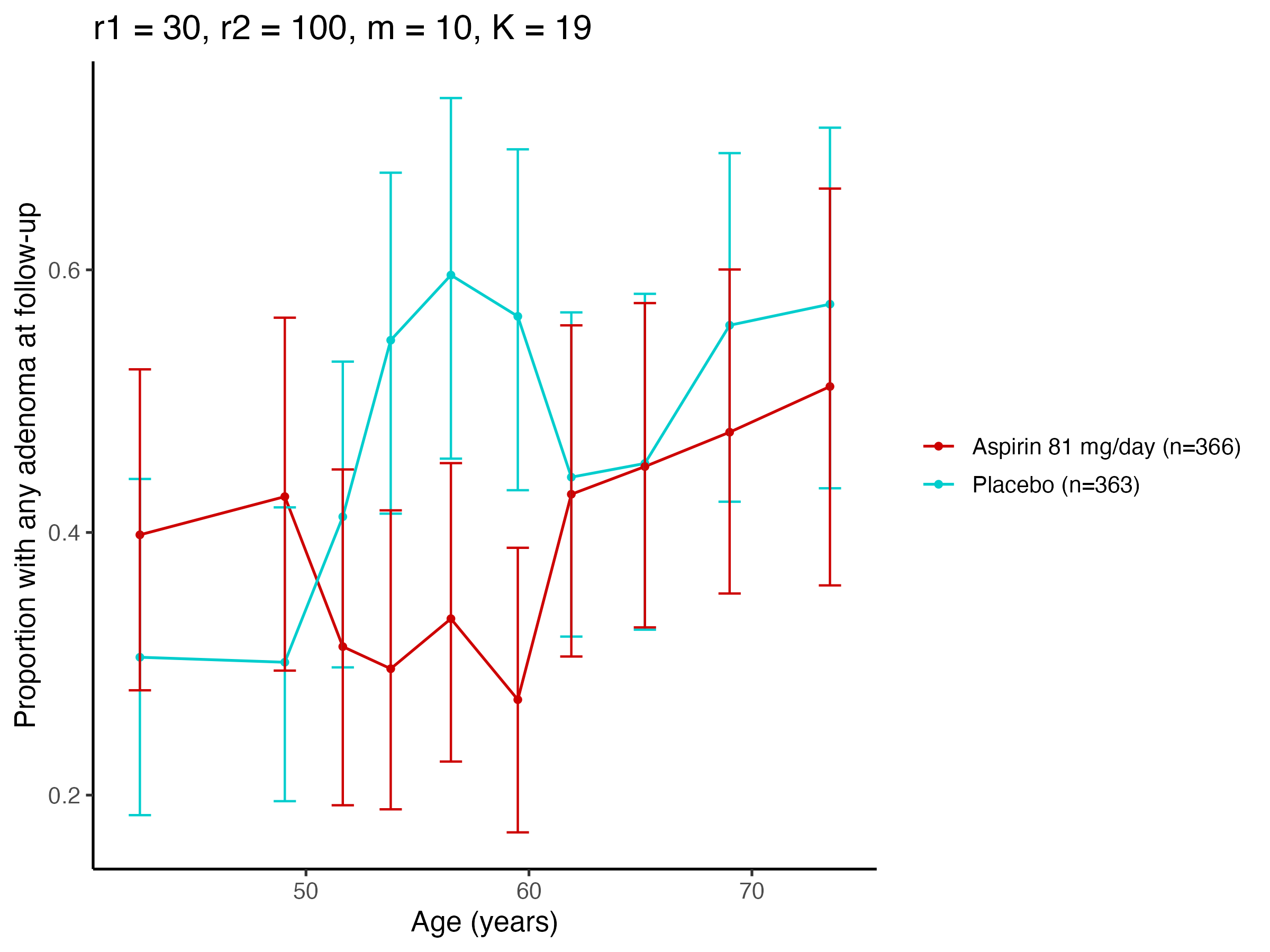}
        \caption{B-STEPP plot for the Aspirin/Folate Polyp Prevention
        Study. Posterior mean adenoma risks for the 81 mg/day aspirin
        and placebo groups are shown across the age-defined STEPP
        subpopulations, together with 95\% equal-tailed credible
        intervals.}
        \label{fig002}
\end{figure}

For each posterior draw, treatment-specific risks in the overlapping
STEPP subpopulations are reconstructed from the elementary-region
parameters using the pooled empirical weights defined in Section~\ref{bstepp}. Specifically,
\[
p_{z,S_j}
=
\sum_{k=1}^{K} w_{jk}p_{zk},
\qquad j=1,\ldots,10,
\]
where $w_{jk}$ denotes the proportion of individuals in subpopulation
$S_j$ belonging to elementary region $D_k$. Posterior means are used
as point estimates, while uncertainty is summarized through 95\%
equal-tailed credible intervals. The resulting B-STEPP curves for the
81 mg/day aspirin and placebo groups are shown in Figure~\ref{fig002}.

Figure~\ref{fig002} suggests the presence of age-dependent treatment
effects. Although the estimated adenoma risk is generally lower in the aspirin group than in the placebo group, the magnitude of the
difference varies across the age-defined subpopulations. In particular, the separation between the two curves is largest among individuals in their mid-to-late fifties, suggesting a stronger protective effect of low-dose aspirin in this age range.

As discussed in Section~\ref{bstepp}, the choice of the STEPP window
parameters may affect the resulting subpopulation structure. We
therefore performed a sensitivity analysis over nearby values of
$r_1$ and $r_2$ to assess the stability of the observed B-STEPP
pattern. The results are shown in the Supplementary Material, and they indicate that the overall shape of the estimated treatment-effect pattern remains stable across the considered choices of $r_1$ and $r_2$: while moderate variations in the magnitude of the estimated subgroup effects can be observed, the location of the strongest apparent treatment benefit remains essentially unchanged. This suggests that the substantive conclusions of the analysis are not driven by a particular choice of STEPP tuning parameters.

\begin{figure}[]
\centering
    \includegraphics[width=0.20\linewidth]{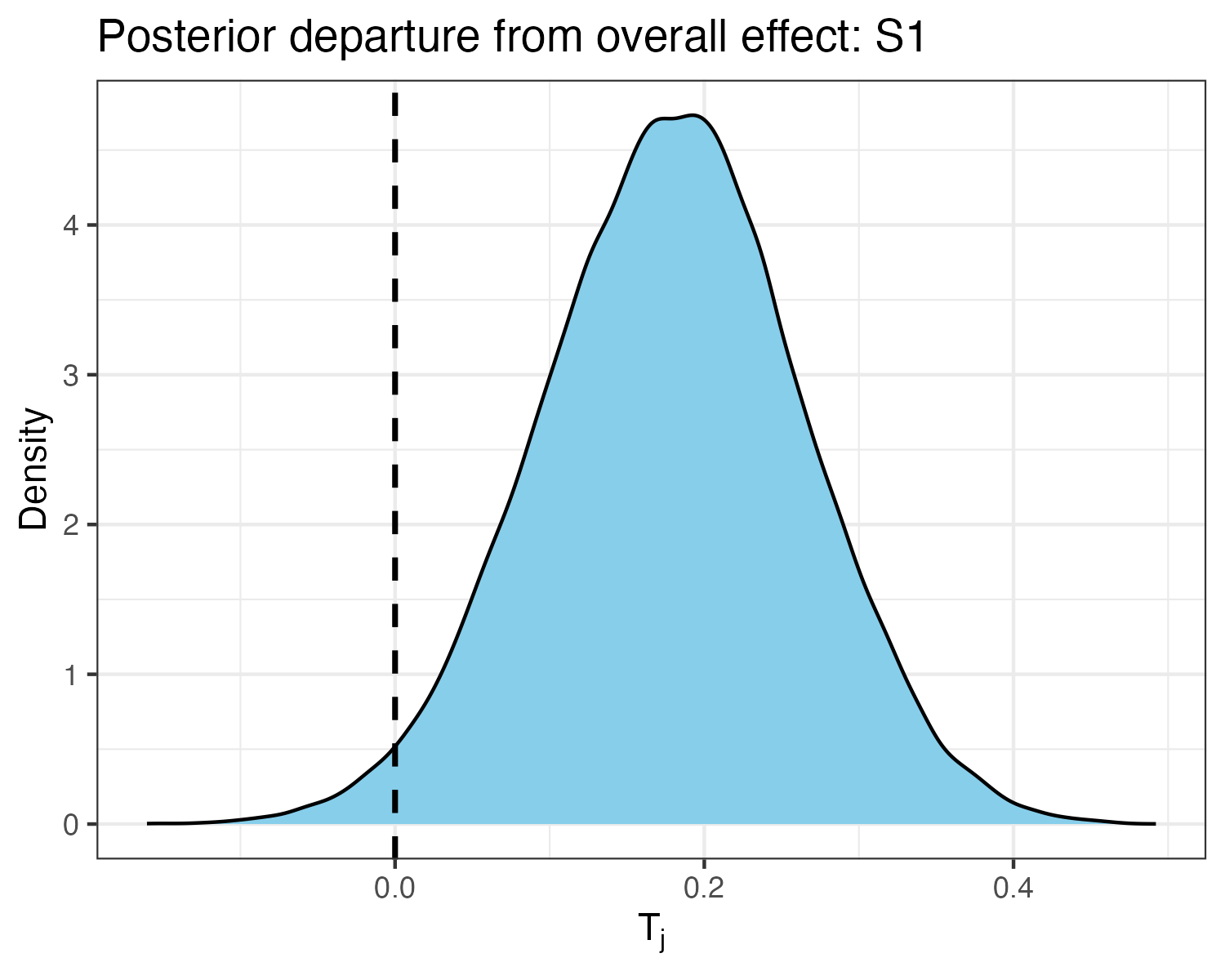}
    \includegraphics[width=0.20\linewidth]{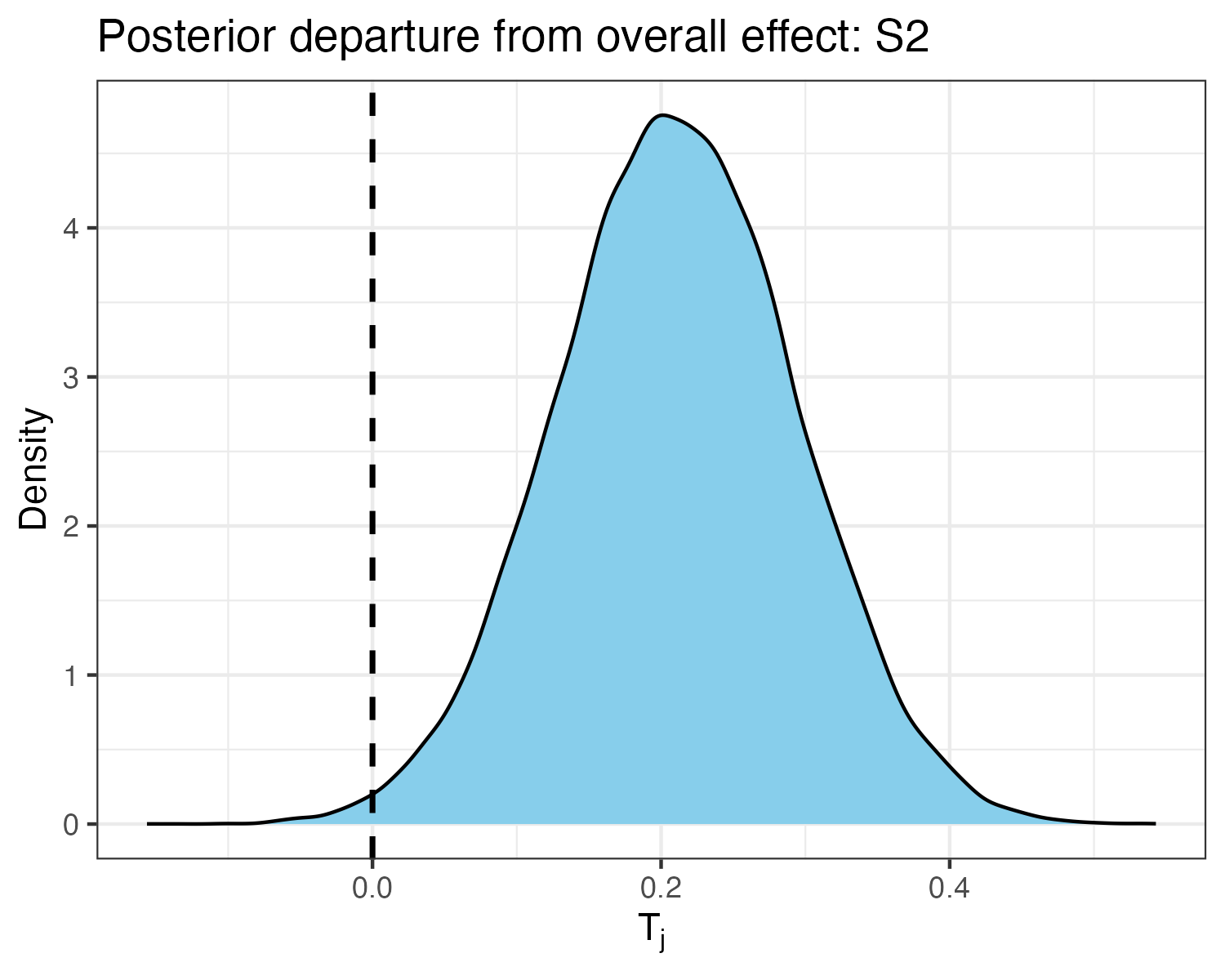}
    \includegraphics[width=0.20\linewidth]{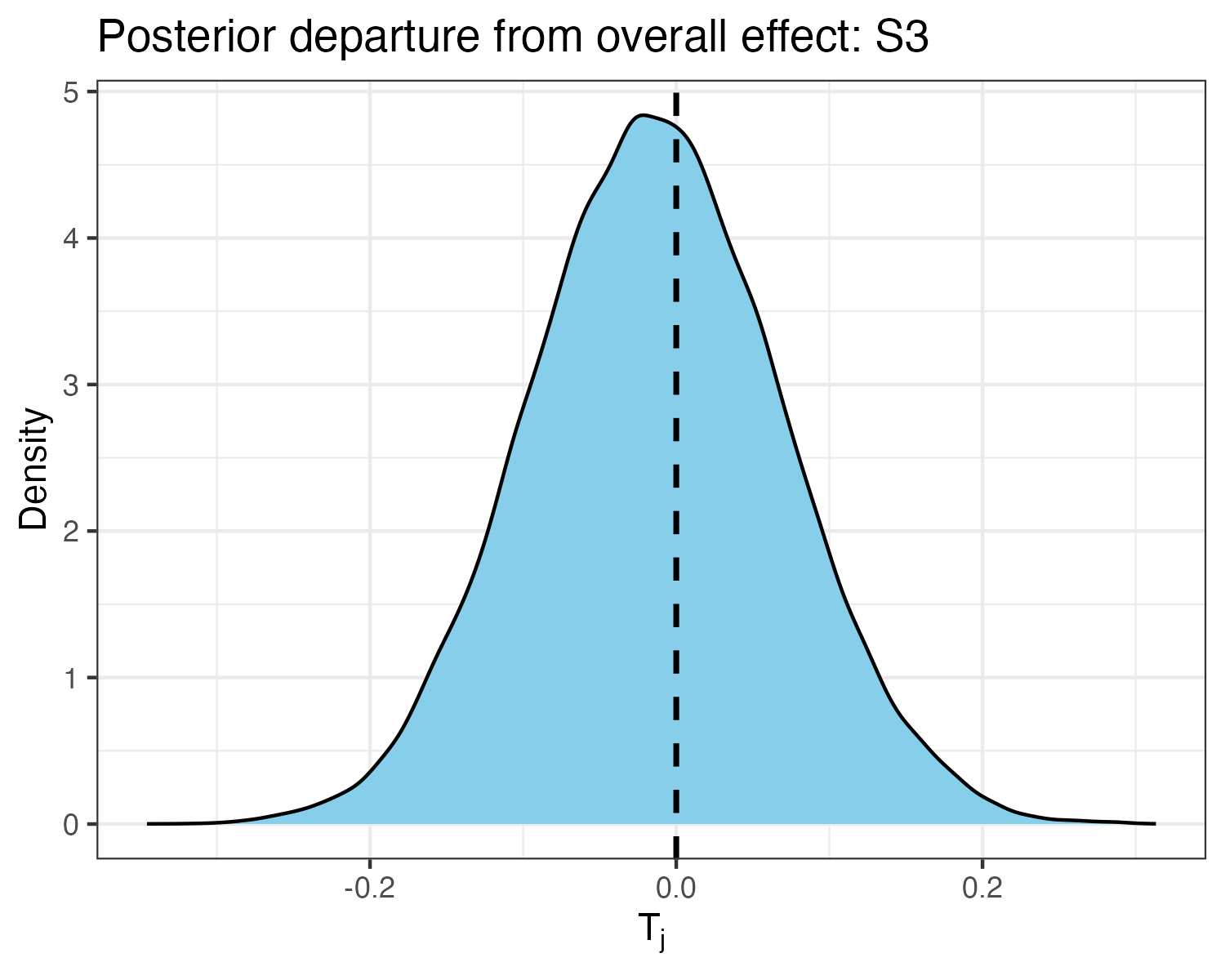}
    \includegraphics[width=0.20\linewidth]{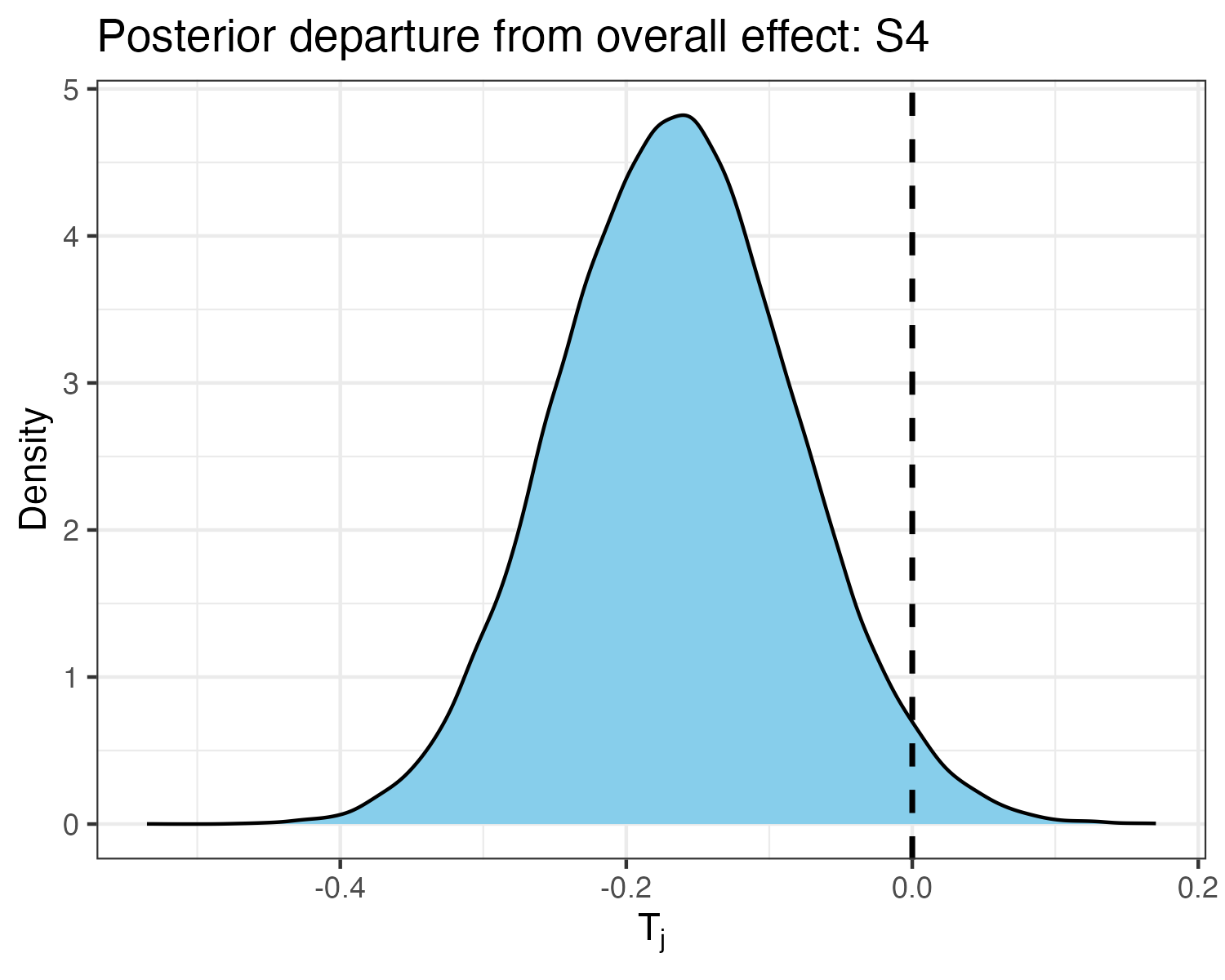}
    \includegraphics[width=0.20\linewidth]{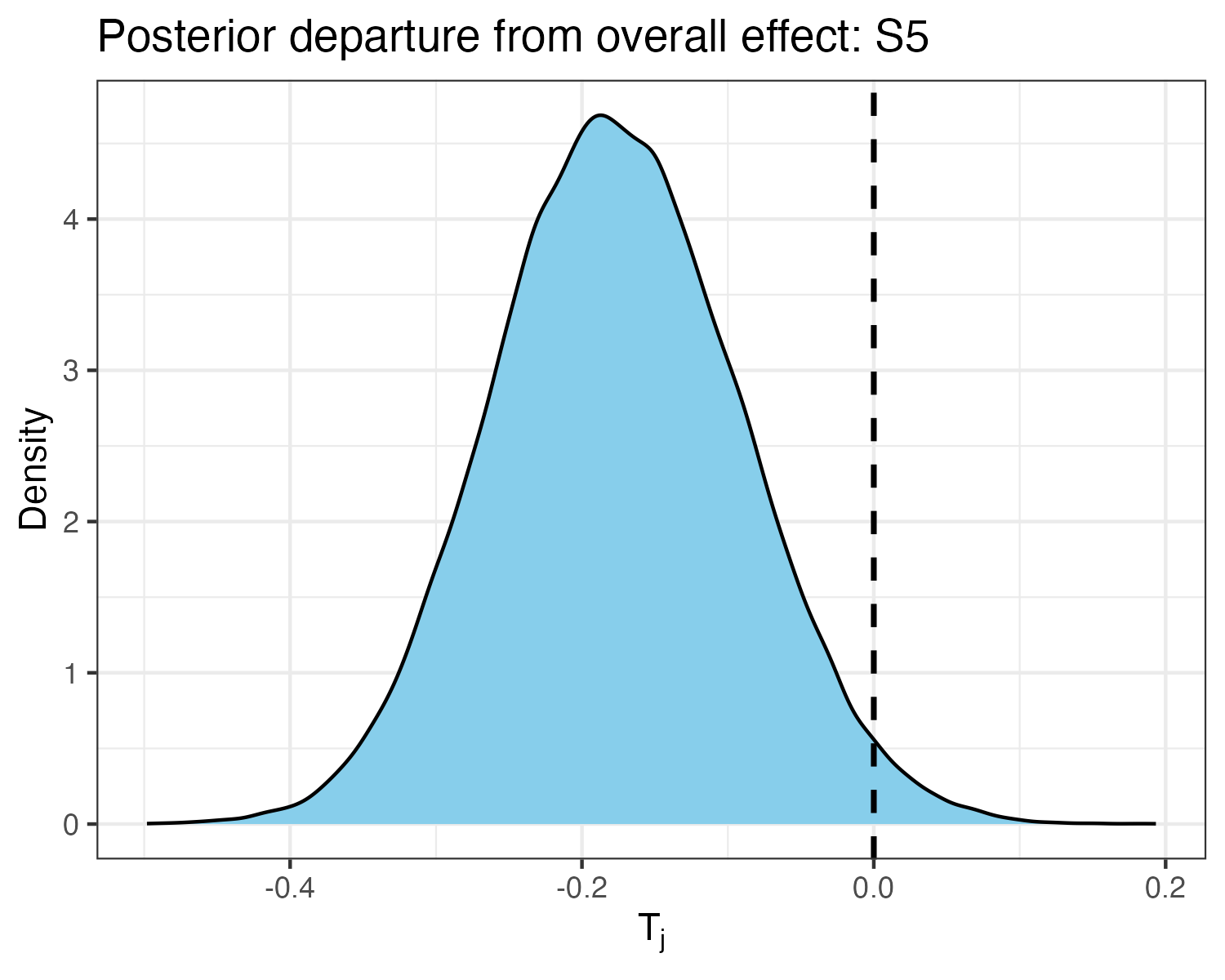}
    \includegraphics[width=0.20\linewidth]{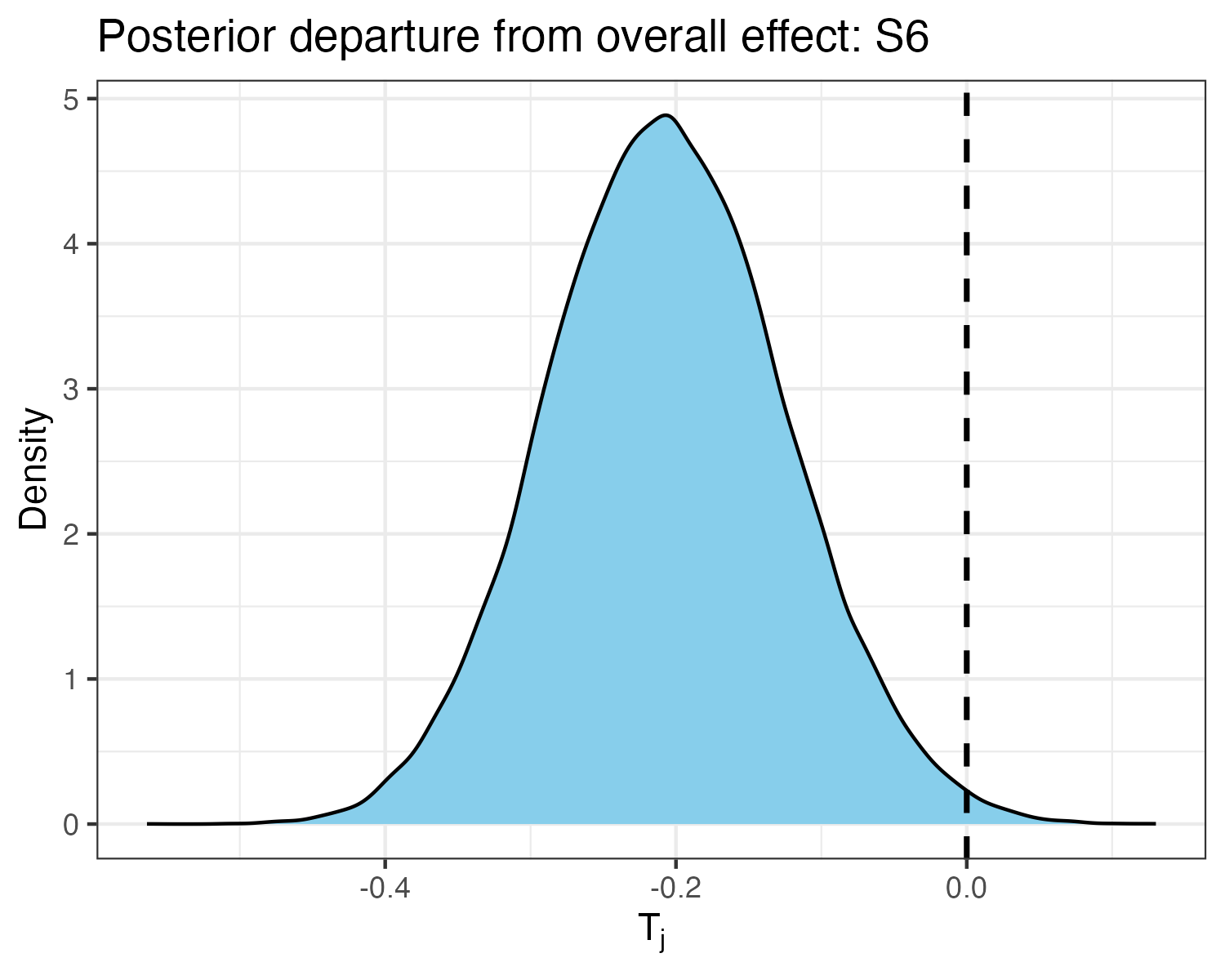}
    \includegraphics[width=0.20\linewidth]{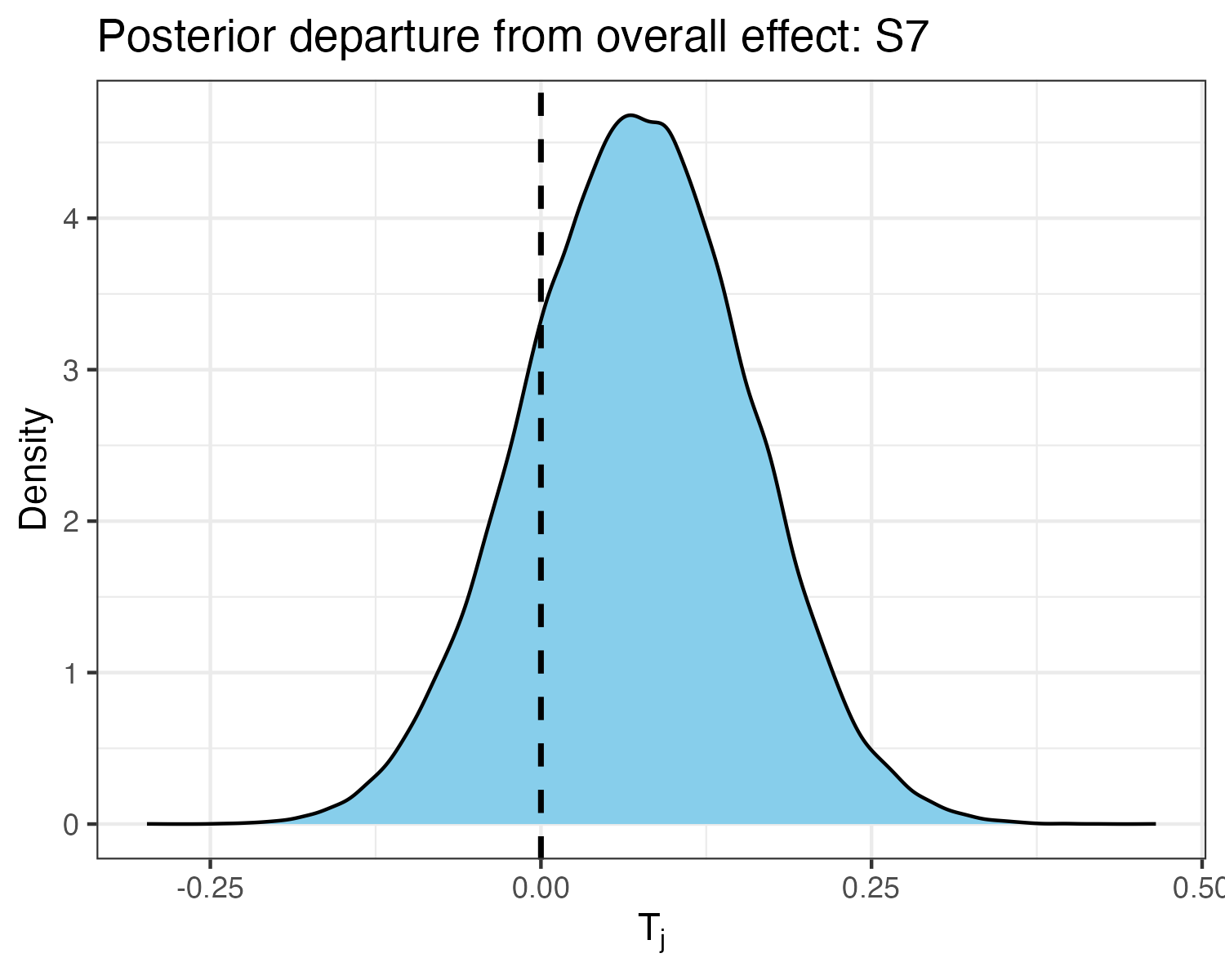}
    \includegraphics[width=0.20\linewidth]{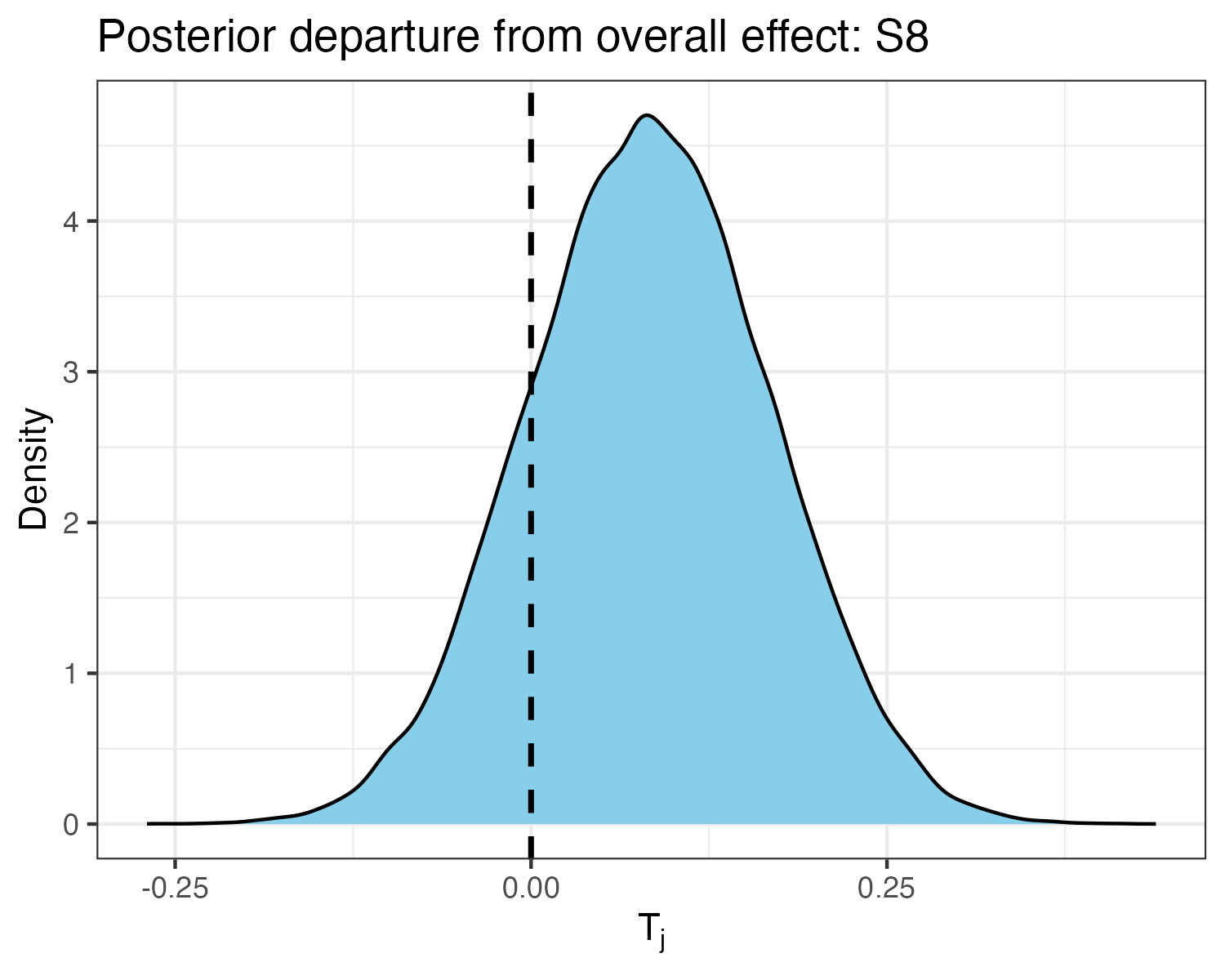}
    \includegraphics[width=0.20\linewidth]{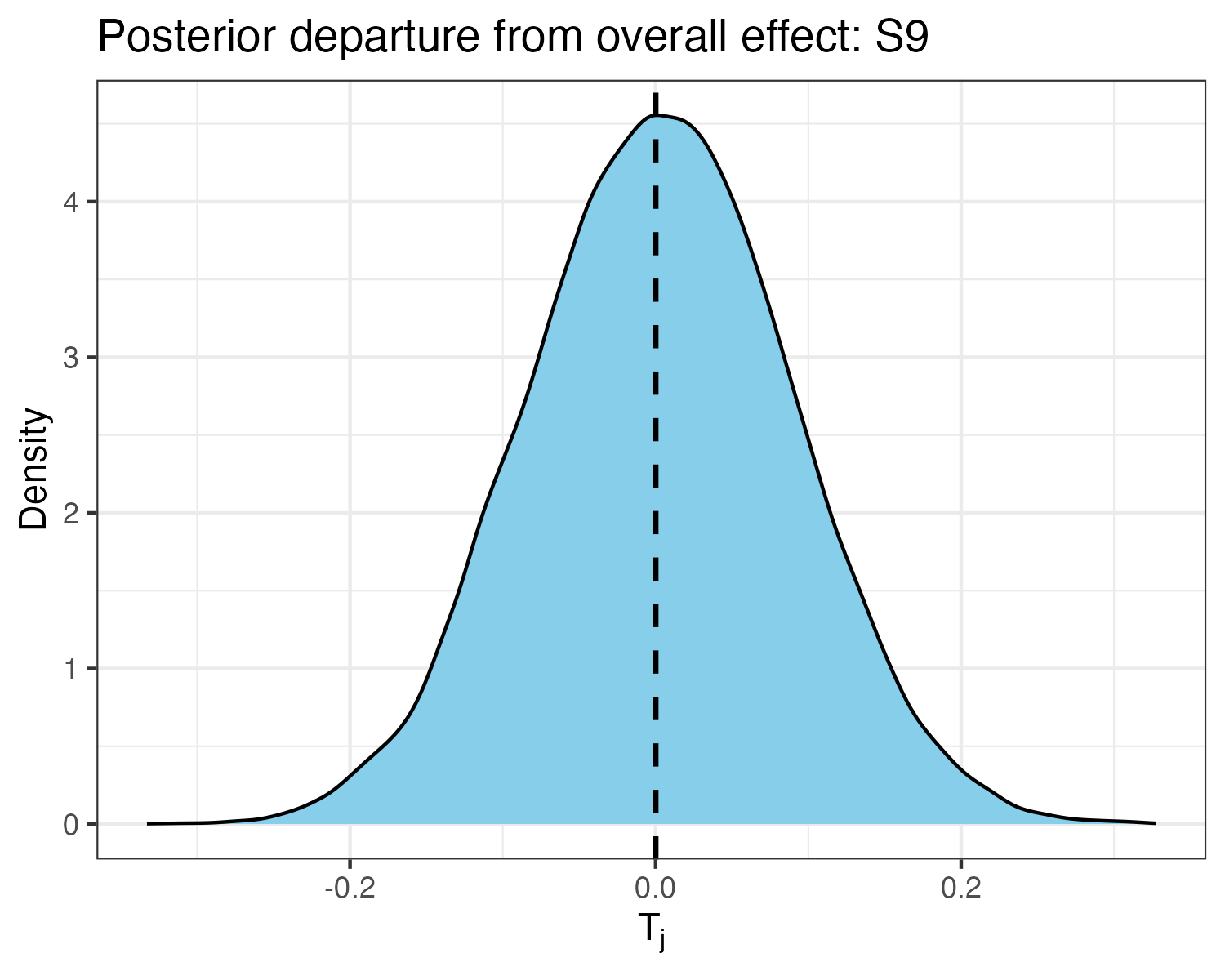}
    \includegraphics[width=0.20\linewidth]{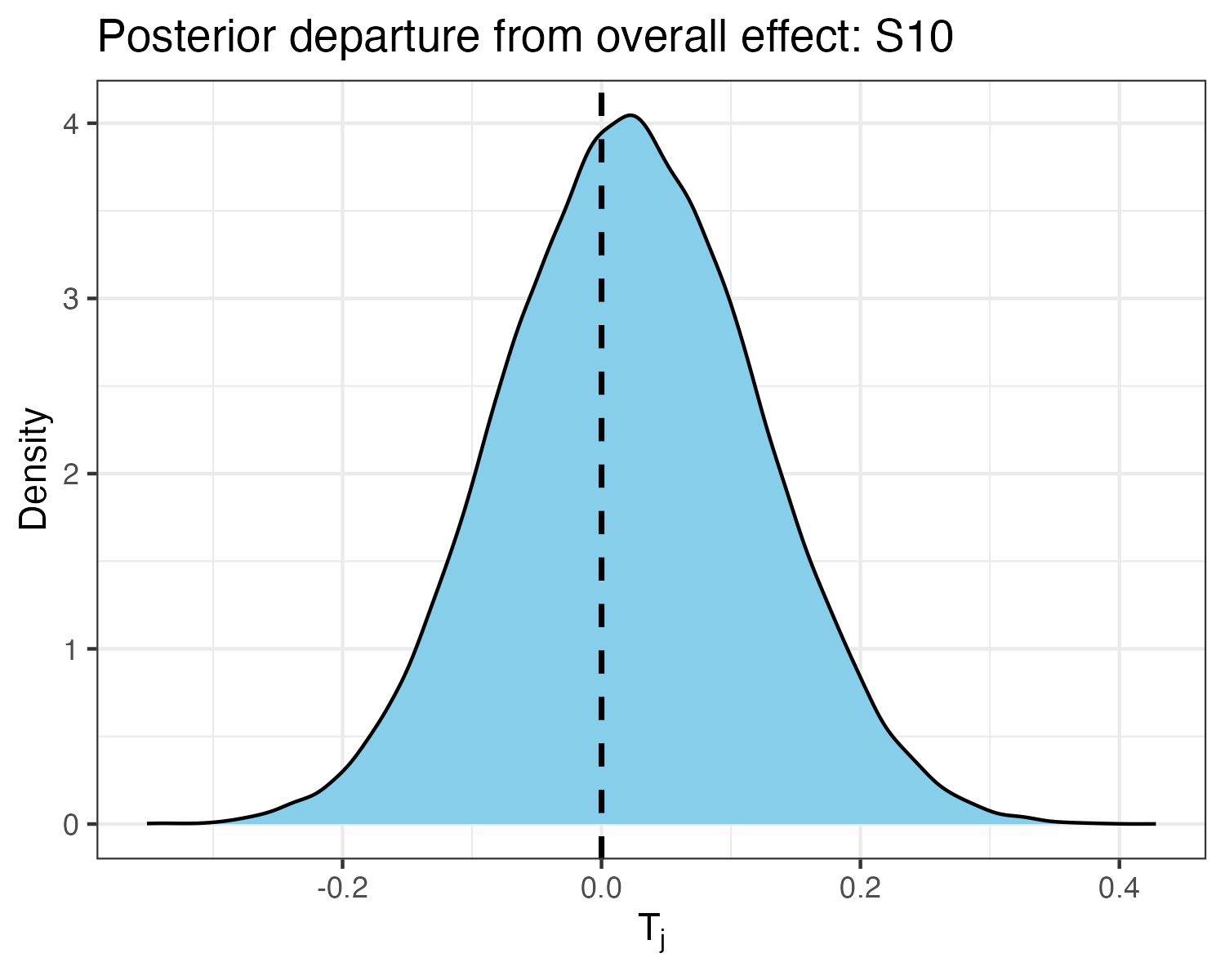}
    \caption{Posterior densities of the local treatment-effect
    departures $T_j=\Delta_j-\Delta_{\mathrm{ALL}}$,
    $j=1,\ldots,10$. The vertical dashed line denotes $T_j=0$.}
    \label{fig004}
\end{figure}

Although Figure~\ref{fig002} provides a graphical indication of
treatment-effect heterogeneity, a more formal Bayesian assessment can
be obtained through the posterior distributions of the $T_j$
statistics introduced in the previous section. For each posterior draw, recall that these quantities are defined as $T_j=\Delta_j-\Delta_{\mathrm{ALL}}$, $j=1,\ldots,10$, where $\Delta_j$ and $\Delta_{\mathrm{ALL}}$ denote, respectively, the subpopulation-specific and overall treatment effects obtained from the same posterior draw. The posterior distributions of the $T_j$, shown in Figure~\ref{fig004}, provide a probabilistic characterization of local departures from the overall treatment effect.

\begin{table}[htbp]
\centering
\caption{Posterior tail probabilities for the local treatment-effect
departures $T_j$, $j=1,\ldots,10$.}
\label{tab:tail_probs}

\begin{tabular}{ccc@{\hspace{1.5cm}}ccc}
\toprule
Subpopulation & Tail probability & Value
& Subpopulation & Tail probability & Value \\
\midrule
$1$  & $P(T_1<0)$   & 0.019
& $6$  & $P(T_6>0)$   & 0.006 \\

$2$  & $P(T_2<0)$   & 0.006
& $7$  & $P(T_7<0)$   & 0.196 \\

$3$  & $P(T_3>0)$   & 0.431
& $8$  & $P(T_8<0)$   & 0.166 \\

$4$  & $P(T_4>0)$   & 0.025
& $9$  & $P(T_9<0)$   & 0.485 \\

$5$  & $P(T_5>0)$   & 0.020
& $10$ & $P(T_{10}<0)$ & 0.414 \\
\bottomrule
\end{tabular}

\end{table}

\begin{figure}[]
        \centering
        \includegraphics[width=0.5\linewidth]{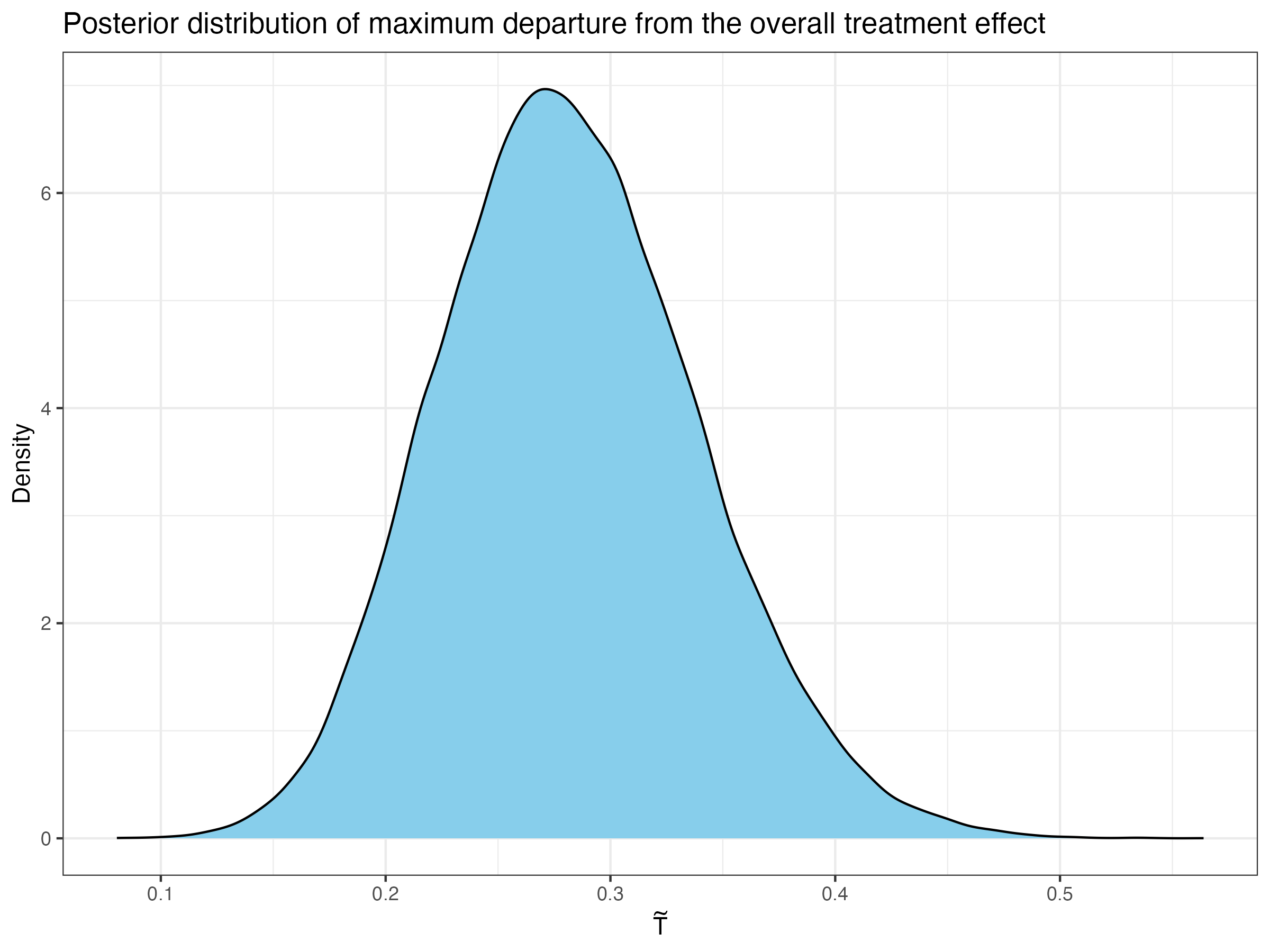}
        \caption{Posterior distribution of the global heterogeneity
        statistic $T_{\max}$.}
        \label{fig005}
\end{figure}

Recall that the $T_j$ statistics do not measure the
magnitude of the subgroup-specific treatment effect itself, but rather its departure from the overall treatment effect. Moreover, both quantities are evaluated within the same posterior draw. Consequently, a subpopulation may exhibit a substantial treatment effect while having a $T_j$ posterior distribution concentrated around zero if its treatment effect is similar to the corresponding overall effect.

The posterior distributions of the $T_j$ statistics and the posterior tail probabilities reported in Table \ref{tab:tail_probs} indicate that the clearest departures from the overall treatment effect occur in subpopulations 2 and 6, with posterior tail probabilities of approximately $0.006$ in both cases. Subpopulations 1, 4, and 5 also show pronounced departures, with corresponding tail probabilities of approximately $0.019$, $0.025$, and $0.020$, respectively. For the remaining subpopulations, the posterior evidence regarding the direction of the departure is less pronounced.

These findings are consistent with the pattern observed in Figure~\ref{fig002}. The subpopulations showing the clearest departures from the overall treatment effect correspond to age regions in which the estimated treatment effect differs most markedly from the overall effect. Taken together, the graphical and posterior summaries indicate that the preventive effect of low-dose aspirin varies across the age-defined subpopulations, with the strongest apparent benefit occurring among individuals in their mid-to-late fifties.

We finally consider the posterior distribution of the global
heterogeneity statistic $T_{\max}$, shown in Figure~\ref{fig005}.
As discussed in the previous section, for any threshold $\gamma>0$, $P(T_{\max}<\gamma\mid Y)$ is the posterior probability that all subpopulation-specific treatment effects differ from the corresponding overall treatment effect by less than $\gamma$ in absolute value. Equivalently, $P(T_{\max}>\gamma\mid Y)$ is the posterior probability that at least one STEPP subpopulation
exhibits an absolute departure from the overall treatment effect greater than $\gamma$.

For this application, the 5th posterior percentile of
$T_{\max}$ is approximately $0.192$. Hence, $P(T_{\max}>0.192\mid Y)=0.95$. Thus, with 95\% posterior probability, the maximum absolute departure of a subpopulation-specific treatment effect from the corresponding overall treatment effect exceeds approximately $0.19$ on the absolute risk-difference scale. The posterior distribution of $T_{\max}$ therefore complements the local $T_j$ summaries by directly quantifying the magnitude of global treatment-effect heterogeneity.

Overall, the Bayesian STEPP analysis is consistent with the conclusions previously reported by the traditional STEPP analysis described in \cite{yip2016subpopulation}. The analysis suggests that the preventive effect of low-dose aspirin varies across age-defined subpopulations and appears strongest among individuals in their mid-to-late fifties. In addition to the graphical B-STEPP representation, the posterior distributions of the local $T_j$ statistics and the global $T_{\max}$ statistic provide probabilistic summaries of the location and magnitude of treatment-effect heterogeneity without relying on the asymptotic or computationally costly permutation-based inference, as one does in the traditional frequentist STEPP approach.

\section{Discussion}
\label{discussion}

We introduced B-STEPP, a Bayesian extension of the
Subpopulation Treatment Effect Pattern Plot methodology, in its implementation for binary outcomes. By exploiting the elementary partition induced by the STEPP design, the proposed approach accounts for the dependence among overlapping subpopulations within a unified probabilistic framework. The use of Beta--Binomial conjugacy leads to a simple and computationally efficient implementation, while the proposed design-calibrated prior links prior regularization to the degree of overlap determined by the STEPP parameters.

The simulation studies showed that B-STEPP accurately recovers
different treatment-effect patterns, including constant, smooth, and
sharply varying effects. The results also supported the proposed prior specification across different overlap configurations and showed that the posterior summaries of heterogeneity respond to increasing departures from a constant treatment effect. Sensitivity analyses further highlighted the importance of considering different choices of the STEPP tuning parameters to ensure robustness of the conclusions.

Comparison with frequentist STEPP showed comparable estimation performance, while B-STEPP provided a substantial computational
advantage. More importantly, B-STEPP embeds treatment effects,
uncertainty, and the dependence induced by overlapping subpopulations
within a single probabilistic model, rather than relying on the permutation-based procedure for inference. This also enables direct posterior statements about both local departures and the magnitude of global treatment-effect heterogeneity relative to clinically meaningful thresholds.

Overall, B-STEPP retains the graphical and exploratory appeal of STEPP while providing a coherent, computationally efficient Bayesian
framework for the analysis of treatment-effect heterogeneity.

Several directions for future research arise naturally. A first extension concerns outcome types beyond binary responses. In particular, extending B-STEPP to time-to-event outcomes would be especially relevant given the widespread use of STEPP in survival settings.

A second direction concerns alternative prior specifications. The present formulation uses a symmetric $\mathrm{Beta}(\lambda,\lambda)$ prior, with $\lambda$ determined by the STEPP design. An extension could consider asymmetric $\mathrm{Beta}(\alpha,\beta)$ priors whose prior mean reflects the overall event rate in the corresponding treatment group, while retaining
a design-based calibration of prior information. This would allow the prior location, as well as its information content, to be adapted to the observed setting.

A third direction concerns the STEPP design itself. In the current
formulation, the subpopulation structure is specified before fitting the Bayesian model through the choice of the STEPP parameters. A natural development would be to incorporate aspects of this design choice directly into the Bayesian framework, allowing uncertainty about the subpopulation structure to be reflected in the resulting inference. This might provide an automatic choice for the design.

Finally, extensions to more complex effect-modifier structures,
including settings involving multiple covariates, could broaden the
range of applications of B-STEPP (and of STEPP in general). These developments may further integrate the exploratory flexibility of STEPP with Bayesian probabilistic inference, taking advantage of its computational efficiency.

\renewcommand{\refname}{References}
\bibliographystyle{plain}
\bibliography{chapter4.bib}

\end{document}